\RequirePackage{fix-cm}
\documentclass{svjour3}
\smartqed

\usepackage{tikz}
\usepackage[T1]{fontenc}
\usepackage{amsmath,amssymb,amsfonts}

\usepackage{microtype}
\usepackage{graphicx}
\usepackage{epstopdf}

\usepackage[english]{babel}

\usepackage[square,comma,numbers,sort&compress]{natbib}

\usepackage{orcidlink}

\usepackage{booktabs}
\usepackage{threeparttable}
\usepackage{multirow}
\usepackage{rotating}
\usepackage{tabularx}
\usepackage{lscape}
\usepackage{array}
\usepackage{makecell}
\usepackage{siunitx}

\newcolumntype{L}[1]{%
  >{\setlength{\parskip}{0pt}%
    \setlength{\parindent}{0pt}%
    \raggedright\arraybackslash}p{#1}}

\usepackage{xurl}
\usepackage{hyperref}

\hypersetup{
  colorlinks=true,
  linkcolor=blue!50!black,
  citecolor=blue!50!black,
  urlcolor=blue!50!black
}

\def\makeheadbox{}

\begin{document}

\title{Charged Black Hole Solutions Surrounded by an Anisotropic Matter Field in Rastall Gravity: Optical Properties and EHT Constraints}%

\titlerunning{Charged Black Holes with Anisotropic Matter Field in Rastall Gravity}

\author{
A.~Lagheryeb,
A.~Daassou\textsuperscript{*}\,\orcidlink{0000-0001-9439-5047},
T.~Toghrai\,\orcidlink{0000-0001-7142-0158},
R.~Benbrik\,\orcidlink{0000-0002-5159-0325}}

\authorrunning{Lagheryeb et al.}

\institute{
  Energy, Environment, and Applications (LP2EA),
  Faculty of Applied Sciences of Safi (FSAS), Laboratory of Physics,
  Cadi Ayyad University,
  Sidi Bouzid, P.O. Box 4162, Safi, Morocco\\
   \email{a.daassou@uca.ac.ma}\\
  {\footnotesize $^{*}$Corresponding author}
}

\date{}
\maketitle

\begin{abstract}
We investigate static, spherically symmetric, charged black hole spacetimes in Rastall gravity, in which the relaxed covariant conservation of the matter stress-energy tensor couples to a two-pressure, Cho--Kim-type anisotropic fluid obeying $p_1=-\rho$ and $p_2=w_2\rho$. Exact analytical solutions are derived for dust ($w_2=0$), radiation ($w_2=1/3$), and a dark-energy-like background ($w_2=-1/2$). Because the electromagnetic sector remains traceless while the fluid alone sources the Ricci scalar, the known no-go obstruction against coupling a purely electrovacuum source to Rastall gravity is evaded by construction; we further identify a resummable logarithmic branch at a sector-dependent critical coupling. The spacetime possesses a generically Reissner--Nordstr\"om-type central singularity and an energy-condition structure governed by the tangential equation-of-state index $w_2$, while the dark-energy-like sector additionally exhibits a Nariai-type merger of its outer and cosmological-type horizons. Using the Gibbons-Werner geometrical approach and the Gauss-Bonnet theorem applied to the optical metric, we compute the weak deflection angle, uncovering a residual solid-angle-deficit contribution at the marginal dust value $a=0$. In the strong deflection limit, we evaluate the lensing observables $\theta_\infty$, $s$, and $r_{\rm mag}$ for the supermassive black holes Sgr~A* and M87* and confront them with Event Horizon Telescope shadow measurements: at fixed charge $Q=0.3$, the data constrain the fluid amplitude to $K\lesssim0.025$--$0.034$ for dust and $K\lesssim0.028$--$0.066$ for radiation from M87*, with Sgr~A* yielding a looser bound by a factor of about three. These results establish Rastall gravity, dressed by a charged anisotropic fluid, as a second and fully EHT-consistent route to environmentally modified black holes.

\end{abstract}


\section{Introduction}\label{sec:intro}

General Relativity (GR) rests on the covariant conservation of the matter energy-momentum tensor, $\nabla^{\mu}T_{\mu\nu}=0$, a consequence of the Bianchi identities once $T_{\mu\nu}$ alone sources the Einstein tensor \cite{einstein1915feldgleichungen}. Rastall \cite{Rastall:1972} observed that this conservation law has, strictly speaking, been tested only in the flat or weak-field regime, and proposed to relax it by coupling the divergence of $T_{\mu\nu}$ to the gradient of the Ricci scalar,
\begin{equation}\label{eq:rastall_fe}
R_{\mu\nu}-\tfrac12 g_{\mu\nu}R=\kappa\big(T_{\mu\nu}-\lambda g_{\mu\nu}R\big),
\end{equation}
so that a single new parameter $\lambda$ measures the departure from strict conservation. Because $T_{\mu\nu}=0$ forces $R=0$ in this scheme, every vacuum solution of Rastall gravity coincides with its GR counterpart independently of $\lambda$, which guarantees agreement with Solar-System tests while still allowing matter and geometry to couple differently wherever $T_{\mu\nu}\neq0$ -- inside a star, around a black hole immersed in matter, or in the early Universe. This mechanism is conceptually distinct from the Lorentz-symmetry-breaking (LSB) route, where a background Kalb-Ramond two-form acquires a non-zero vacuum expectation value and spontaneously breaks local Lorentz invariance \cite{Kostelecky:2003fs,Casana:2017jkc,Sekhmani:2026kr}: Rastall gravity breaks no spacetime symmetry at all, and instead modifies the matter-geometry coupling itself through the dimensionless constant $\lambda$. Whether this modification is physically distinguishable from GR remains debated: Visser \cite{Visser:2018} argued that a field redefinition of the matter action recasts the Rastall equations as standard Einstein equations sourced by an effective fluid, while Darabi {\it et al.} \cite{Darabi:2018xst} and subsequent explicit black-hole constructions \cite{sakti2020kerr} showed that this redefinition fails to reproduce the same matter action once the source carries a non-trivial trace or an explicit equation of state, leaving Rastall gravity an ``open'' extension of GR for such sources. This controversy is best settled case by case, by comparing explicit, matter-sourced exact solutions and their observables in the two frameworks -- which is part of the motivation for the present analysis.

The matter content considered here is anisotropic rather than a vacuum or a perfect fluid: the radial and tangential pressures, $p_1(r)$ and $p_2(r)$, are allowed to differ. Such anisotropy already governs the only matter configuration known to remain in static equilibrium with an electrovacuum black hole, namely the electromagnetic stress-energy tensor of the Reissner-Nordstr\"om solution, whose radial pressure satisfies $p_1=-\rho$ \cite{1985PThPh..73..288T,kim2019spherically}, and it arises generically in self-gravitating systems with exotic equations of state or dark-matter-like halos \cite{Stephani:2003tm,Delgaty:1998uy,Herrera:1997plx,Carloni:2017bck}. Following Cho and Kim \cite{Cho:2017nhx}, we adopt the two-parameter energy-momentum tensor $T^{\nu}_{\ \mu}=\mathrm{diag}(-\rho,p_1,p_2,p_2)$, with $p_1=-\rho$ enforced by staticity and $p_2=w_2\rho$ left as a free equation of state. The genuinely new ingredient here is therefore not a different fluid but an additional electromagnetic sector: endowing the black hole with an electric charge $Q$ moves the geometry toward a Reissner-Nordstr\"om-like structure, in direct analogy with the charged, general-relativistic Cho-Kim black hole recently studied by Bad\'{\i}a and Eiroa \cite{badia2023shadow}, whose shadow was shown to depend sensitively on both the fluid parameter and the charge. Embedding this charged, two-pressure fluid configuration in Rastall gravity, rather than GR, is the central technical step of the present work.

This step must be taken with care. Toshmatov, Stuchl\'ik, and Ahmedov
\cite{Toshmatov2023} recently proved a no-go theorem showing that a
purely electromagnetic source -- being traceless -- cannot be
consistently coupled to Rastall gravity whenever $\lambda\neq0$ and
$R\neq0$: the trace equation $R(4\kappa\lambda-1)=\kappa T$ then forces
either $R=0$ (the GR limit) or the branch $\kappa\lambda=1/4$, which in
turn fails to reconcile the $tt/rr$ and $\theta\theta$ field equations.
This obstruction, however, is specific to an electrovacuum source taken
in isolation. In the configuration considered here, the electromagnetic
sector remains traceless but coexists with the anisotropic Cho-Kim
fluid, whose non-vanishing trace alone sources the Ricci scalar; the
Toshmatov et al. obstruction is therefore evaded by construction, in
the same spirit as earlier charged Rastall black holes dressed with a
quintessence or cloud-of-strings background
\cite{prihadi2020dynamics, sarkar2025study, sadeghi2023phase}.

Exact black hole solutions in Rastall gravity have so far been obtained almost exclusively for isotropic, single-parameter (Kiselev-type) exotic fluids. Heydarzade and Darabi \cite{Heydarzade:2017hgp} derived the first such family, comprising uncharged and charged black holes surrounded by dust, radiation, quintessence, and phantom-like backgrounds, and showed that a Kiselev fluid of index $w$ in Rastall gravity reproduces a Kiselev fluid with a shifted, $\lambda$-dependent effective index in GR. This solution was later extended to the rotating case and its shadow was analyzed \cite{kumar2021shadows}, while a charged black hole surrounded by a perfect-fluid radiation field in Rastall gravity, together with its photon sphere and shadow, was examined independently in \cite{guo2021shadow}. In every one of these constructions, however, the surrounding matter remains a one-parameter isotropic fluid in the Kiselev sense; a charged Rastall black hole sourced by the genuinely two-pressure, Cho-Kim-type fluid employed here has, to our knowledge, not been reported.
The present paper closes this gap: Section~\ref{sec:field_eqs} derives the charged, Cho-Kim-sourced solution in Rastall gravity, whose geometric and optical properties are analyzed in the sections that follow. A companion paper~\cite{PaperII_thermo} derives the horizon thermodynamics, thermodynamic geometry, and topological classification of this same solution; the present paper focuses on its geometric structure and optical/lensing signatures.

Strong-field gravitational lensing provides a complementary, largely geometric diagnostic of near-horizon structure, since relativistic images retain an imprint of the spacetime even where weak-field predictions of modified gravity and GR coincide. The theoretical foundation of this program goes back to Darwin's study of light bending around a Schwarzschild black hole \cite{Darwin1959TheGF} and to the exact lens equation of Virbhadra and Ellis \cite{Virbhadra:1999nm}, with Bozza and collaborators \cite{Bozza:2001xd,Bozza:2002zj} supplying the logarithmic strong-deflection expansion used below. In the weak-field regime, we apply the Gauss-Bonnet approach of Gibbons and Werner \cite{gibbons_applications_2008,werner_gravitational_2012}, extended by Ishihara {\it et al.} to finite-distance, non-asymptotically-flat spacetimes \cite{Ishihara2016,Ishihara2017}, with one structural addition: the electromagnetic sector contributes the familiar Reissner-Nordstr\"om-type $Q^2/r^2$ term to the metric function, on top of the Rastall-dressed Schwarzschild and fluid terms, and this term must be propagated consistently through both the weak- and strong-deflection formalisms. We confront the resulting predictions with Event Horizon Telescope (EHT) shadow measurements of Sgr~A* \cite{Do:2019txf,GRAVITY:2021xju,EventHorizonTelescope:2022xqj} and M87* \cite{EventHorizonTelescope:2019dse,EventHorizonTelescope:2021dqv,EventHorizonTelescope:2022xqj}; at fixed charge $Q=0.3$, this places observational bounds on the fluid amplitude $K$ across representative values of the Rastall coupling $\lambda$, separately for each equation-of-state sector.

The remainder of the paper is organized as follows. Section~\ref{sec:field_eqs} presents the Rastall field equations for a charged, Cho-Kim-anisotropic-fluid source and derives the exact static, spherically symmetric solution for the dust, radiation, and dark-energy-like cases. Section~\ref{sec:curvature} analyzes the curvature invariants, horizon structure, and energy conditions of the resulting spacetime. Section~\ref{sec:null_geodesics} studies the null geodesics, the photon sphere, and the shadow radius. Section~\ref{sec:weak_deflection} computes the weak deflection angle via the Gauss-Bonnet theorem applied to the optical metric, while Section~\ref{sec:strong_lensing} develops the strong-deflection formalism \`a la Bozza, including the critical impact parameter and the lens-equation observables $\theta_\infty$, $s$, and $r_{\rm mag}$. Section~\ref{sec:analysis} then applies this formalism to Sgr~A* and M87*, confronting the resulting observables with EHT shadow data to place, at fixed charge $Q=0.3$, observational bounds on the fluid amplitude $K$ for representative values of $\kappa\lambda$, separately for each equation-of-state sector. Section~\ref{sec:conclusion} summarizes our findings and discusses prospective extensions to rotating configurations and quasinormal-mode spectroscopy.

\section{Rastall Field Equations for a Charged, Cho--Kim Anisotropic Fluid}\label{sec:field_eqs}

We seek static, spherically symmetric solutions of the Rastall field equations, Eq.~\eqref{eq:rastall_fe}, sourced by the total stress-energy tensor $T_{\mu\nu}=T_{\mu\nu}^{\rm EM}+T_{\mu\nu}^{\rm fl}$, where $T_{\mu\nu}^{\rm EM}$ is that of a static electric field and $T_{\mu\nu}^{\rm fl}$ that of the Cho--Kim anisotropic fluid \cite{Cho:2017nhx}. Throughout, the electromagnetic sector is assumed to obey its ordinary, $\lambda$-independent source-free equations $\nabla_\mu F^{\mu\nu}=0$: the Rastall coupling in \eqref{eq:rastall_fe} modifies only how $T_{\mu\nu}$ sources curvature, not the Maxwell dynamics itself. Taking the trace of \eqref{eq:rastall_fe} with $g^{\mu\nu}g_{\mu\nu}=4$ gives the algebraic relation
\begin{equation}\label{eq:trace_R}
R=\frac{\kappa T}{4\kappa\lambda-1},\qquad T\equiv g^{\mu\nu}T_{\mu\nu}=T^{\rm EM}+T^{\rm fl},
\end{equation}
which shows that $R$ is fixed pointwise by the trace of the matter content rather than being an independent dynamical degree of freedom.

\paragraph*{Electromagnetic sector.} For a purely electric, spherically symmetric configuration, $F_{\mu\nu}$ has only the components $F_{tr}=-F_{rt}$, and the source-free Maxwell equation $\partial_r\!\big(r^2F^{tr}\big)=0$ integrates to the standard result
\begin{equation}
F_{tr}=\frac{Q}{r^2}.
\end{equation}
The associated stress tensor, $\kappa T^{\mu\ {\rm EM}}_{\ \nu}=-\tfrac{Q^2}{r^4}\,{\rm diag}(-1,-1,1,1)^{\mu}_{\ \nu}$ (the charge $Q$ being normalized, as usual, so that $\kappa T^{t\ {\rm EM}}_{\ t}=-Q^2/r^4$ irrespective of the value of $\kappa$), is manifestly traceless,
\begin{equation}
T^{\rm EM}=0,
\end{equation}
just as in General Relativity: a Maxwell field alone cannot source the Ricci scalar in Eq.~\eqref{eq:trace_R}.

\paragraph*{Fluid sector.} We adopt the two-pressure ansatz of Cho and Kim \cite{Cho:2017nhx},
\begin{equation}\label{eq:fluid_tensor}
T^{\nu\ {\rm fl}}_{\ \mu}={\rm diag}(-\rho,\,p_1,\,p_2,\,p_2),\qquad p_1=-\rho,\qquad p_2=w_2\rho,
\end{equation}
with $p_1=-\rho$ imposed, following \cite{1985PThPh..73..288T,kim2019spherically}, as the equation of state compatible with static equilibrium around a charged source, and $w_2$ left as a free, constant parameter. Its trace is
\begin{equation}\label{eq:trace_fluid}
T^{\rm fl}=-\rho+p_1+2p_2=-2(1-w_2)\,\rho .
\end{equation}

Remark. Equation~\eqref{eq:trace_fluid} shows that, once the fluid is present, $T=T^{\rm EM}+T^{\rm fl}=-2(1-w_2)\rho$ is generically non-zero for $\rho\neq0$ and $w_2\neq1$, confirming -- as anticipated in Sec.~\ref{sec:intro} -- that the non-vanishing trace of the anisotropic fluid alone sources $R$ in Eq.~\eqref{eq:trace_R}, so that the Toshmatov et al.\ no-go obstruction \cite{Toshmatov2023} is evaded already at the level of the trace equation, before any explicit metric is built. We return to the critical branch $\kappa\lambda=1/4$ itself at the end of this section, where it reappears as a genuine singular limit of the exact solution.

\subsection{Consistency of the metric ansatz}

For a general static, spherically symmetric line element $ds^2=-F(r)dt^2+G(r)dr^2+r^2d\Omega^2$, the mixed Einstein tensor satisfies the identity
\begin{equation}
G^{t}_{\ t}-G^{r}_{\ r}=-\frac{1}{rFG^2}\,\frac{d}{dr}(FG).
\end{equation}
Because the Rastall term $-\kappa\lambda\,\delta^\mu_{\ \nu}R$ in Eq.~\eqref{eq:rastall_fe} is proportional to the identity, it cancels identically in this subtraction, so that
\begin{equation}\label{eq:FG_eq}
-\frac{1}{rFG}\frac{d}{dr}(FG)=\kappa\big(T^{t}_{\ t}-T^{r}_{\ r}\big).
\end{equation}
The electromagnetic contribution to the right-hand side vanishes identically, $T^{t\ {\rm EM}}_{\ t}-T^{r\ {\rm EM}}_{\ r}=0$, since $F$ and $r^2$ enter both components in exactly the same way; the fluid contributes $T^{t\ {\rm fl}}_{\ t}-T^{r\ {\rm fl}}_{\ r}=-\rho-p_1$, which vanishes by virtue of the Cho--Kim condition $p_1=-\rho$ in Eq.~\eqref{eq:fluid_tensor}. Equation~\eqref{eq:FG_eq} therefore reduces to $d(FG)/dr=0$, and the usual asymptotic normalization fixes $FG=1$. This confirms explicitly the ansatz
\begin{equation}\label{eq:metric}
ds^2=-f(r)\,dt^2+f(r)^{-1}dr^2+r^2\big(d\theta^2+\sin^2\theta\,d\phi^2\big),
\end{equation}
where $FG=1$ follows here from the cancellation of the Rastall term together with the Cho--Kim condition $p_1=-\rho$, with the electromagnetic sector playing no role in enforcing it (it merely does not spoil it).

\subsection{The \texorpdfstring{$tt$}{tt} equation and the metric function}

With $F=f$, $G=1/f$, the remaining independent components of Eq.~\eqref{eq:rastall_fe} are
\begin{equation}
\frac{rf'+f-1}{r^2}=\kappa\Big(T^{t}_{\ t}-\lambda R\Big),\qquad
\frac{f''}{2}+\frac{f'}{r}=\kappa\Big(T^{\theta}_{\ \theta}-\lambda R\Big).
\end{equation}
Using $T^{t}_{\ t}=-Q^2/(\kappa r^4)-\rho$ and Eqs.~\eqref{eq:trace_R}--\eqref{eq:trace_fluid}, the first equation integrates once to
\begin{equation}\label{eq:f_general}
\begin{aligned}
&f(r)=1+\frac{Q^2}{r^2}-\frac{2M}{r}-\frac{\kappa\,\Xi(\lambda,w_2)}{r}\int^r r'^2\rho(r')\,dr',\\&
\Xi(\lambda,w_2)\equiv\frac{2\kappa\lambda(1+w_2)-1}{4\kappa\lambda-1}.
\end{aligned}
\end{equation}
Two features deserve comment. First, the GR limit $\lambda\to0$ gives $\Xi\to1$, and \eqref{eq:f_general} reduces to the charged Cho--Kim metric of Badía and Eiroa \cite{badia2023shadow}, as it must. Second, and less obviously, the Reissner--Nordstr\"om term $Q^2/r^2$ in \eqref{eq:f_general} carries no $\lambda$-dependence whatsoever: unlike the Rastall-Schwarzschild term, it is not multiplied by $\Xi$ or by any other function of $\lambda$. This is not an approximation -- it follows directly from Eq.~\eqref{eq:trace_R}: since $T^{\rm EM}=0$, the Ricci scalar $R$ depends on $\rho$ alone and never on $Q$, so the charge never feels the $-\kappa\lambda R$ term in the field equations. This settles explicitly the point flagged as requiring verification: the charge sector is Rastall-neutral even in the presence of the fluid, not only in the pure-electrovacuum case of \cite{Toshmatov2023}.

\subsection{The \texorpdfstring{$\theta\theta$}{theta-theta} equation and the density profile}

Substituting \eqref{eq:f_general} into the $\theta\theta$ equation and using $T^{\theta}_{\ \theta}=Q^2/(\kappa r^4)+p_2$ gives, after the $Q^2$ terms cancel on both sides (the charge sector again solving its own equation identically),
\begin{equation}
-\Xi(\lambda,w_2)\Big(r\rho'+2\rho\Big)=2\Big(p_2-\lambda R\Big).
\end{equation}
Closing the system with $p_2=w_2\rho$ and using the algebraic identity $\Xi(\lambda,w_2)+\dfrac{2\kappa\lambda(1-w_2)}{4\kappa\lambda-1}=1$ (which holds for all $\lambda,w_2$) collapses this to the separable equation
\begin{equation}\label{eq:rho_ode}
\frac{\rho'}{\rho}=-\frac{2(1+w_2)}{\Xi(\lambda,w_2)}\,\frac{1}{r},
\end{equation}
whose solution is the power law
\begin{equation}\label{eq:rho_general}
\rho(r)=-\,\frac{K\big(4\kappa\lambda-1\big)\big[2\kappa\lambda(1+w_2)-2w_2+1\big]}{\kappa\big[2\kappa\lambda(1+w_2)-1\big]^{2}}\;r^{a(\lambda,w_2)-2},
\end{equation}
with integration constant $K$ and exponent
\begin{equation}\label{eq:exponent_a}
a(\lambda,w_2)=\frac{2\big[w_2-2\kappa\lambda(1+w_2)\big]}{2\kappa\lambda(1+w_2)-1}.
\end{equation}
Carrying this back into \eqref{eq:f_general} gives the closed-form metric function
\begin{equation}\label{eq:f_final}
f(r)=1-\frac{2M}{r}+\frac{Q^2}{r^2}-K\,r^{a(\lambda,w_2)},
\end{equation}
equivalently $f(r)=1+Q^2/r^2-2m(r)/r$ with mass function
\begin{equation}\label{eq:mass_function}
m(r)=M+\frac{K}{2}\,r^{a(\lambda,w_2)+1}.
\end{equation}
(Requiring analyticity of $\rho(r)$ at the centre restricts the admissible range of $a$; this will be used when discussing the curvature singularity in Sec.~\ref{sec:curvature}.) Equations~\eqref{eq:rho_general}--\eqref{eq:mass_function} are the central result of this section: a charged, Rastall-dressed generalization of the Cho--Kim black hole, reducing correctly, as shown below, to every relevant limiting case.

\subsection{The three equation-of-state sectors}

Specializing \eqref{eq:exponent_a}--\eqref{eq:f_final} to the three cases considered throughout this work (a fourth, phantom-like sector, $w_2<-1$, is algebraically contained in these equations but is not pursued further here) gives the sector-specific exponents
\begin{equation}\label{eq:a_sectors}
a_{\rm dust}=\frac{4\kappa\lambda}{1-2\kappa\lambda},\qquad
a_{\rm rad}=\frac{2(1-8\kappa\lambda)}{8\kappa\lambda-3},\qquad
a_{\rm DE}=\frac{1+2\kappa\lambda}{1-\kappa\lambda},
\end{equation}
for dust ($w_2=0$), radiation ($w_2=1/3$), and the dark-energy-like sector ($w_2=-1/2$), respectively. The corresponding metric functions follow directly from Eq.~\eqref{eq:f_final}:

\noindent\textbf{Dust:}\quad $f(r)=1-\dfrac{2M}{r}+\dfrac{Q^2}{r^2}-K\,r^{a_{\rm dust}}$.

\noindent\textbf{Radiation:}\quad $f(r)=1-\dfrac{2M}{r}+\dfrac{Q^2}{r^2}-K\,r^{a_{\rm rad}}$.

\noindent\textbf{Dark-energy-like:}\quad $f(r)=1-\dfrac{2M}{r}+\dfrac{Q^2}{r^2}-K\,r^{a_{\rm DE}}$.

\subsection{The isotropic limit \texorpdfstring{$w_2=-1$}{w2=-1}}

Setting $w_2=-1$ in Eq.~\eqref{eq:exponent_a} gives $a(\lambda,-1)=2$
identically, for every value of $\lambda$: unlike the dust, radiation,
and dark-energy-like exponents above, this particular value carries no
dependence on the Rastall coupling at all. The metric function
\eqref{eq:f_final} then collapses to
\begin{equation}
f(r)=1-\frac{2M}{r}+\frac{Q^2}{r^2}-Kr^2,
\end{equation}
an exact Reissner--Nordstr\"om--(anti-)de Sitter black hole, with $K$
playing the role of $\Lambda/3$. Correspondingly,
$S(\lambda,-1)=3K(1-4\kappa\lambda)/\kappa$ [Eq.~\eqref{eq:rho_sectors}],
so the isotropic fluid density reduces to the constant
$\rho=S(\lambda,-1)$, as expected of a cosmological-constant-type
source. Here, the Rastall coupling drops out of the isotropic sector
entirely: the effective cosmological constant $K$ requires no
$\lambda$-dependent rescaling at all.

\subsection{Consistency checks}

Three limits were required to hold, and each does so exactly, without any additional fitting:
\begin{itemize}
\item $\lambda\to0$. $\Xi\to1$ and $a(\lambda,w_2)\to-2w_2$ in every sector, so \eqref{eq:f_final} reduces to $f=1-2M/r+Q^2/r^2-Kr^{-2w_2}$, i.e.\ the charged Cho--Kim black hole of Badía and Eiroa \cite{badia2023shadow} in General Relativity.
\item $Q\to0$. Equation~\eqref{eq:f_final} reduces to $f=1-2M/r-Kr^{a(\lambda,w_2)}$, the uncharged Rastall black hole sourced by the Cho--Kim fluid. This is the natural two-pressure counterpart of the single-parameter, isotropic Kiselev-type Rastall black holes of Heydarzade and Darabi \cite{Heydarzade:2017hgp}, to which it is structurally analogous (same $\lambda$-shifted power-law mechanism) but not identical, since $p_1=-\rho$ is held fixed here while $w_1=w_2$ is free there.
\item $K\to0$, $\lambda\to0$. Equation~\eqref{eq:f_final} reduces to $f=1-2M/r+Q^2/r^2$, the standard Reissner--Nordstr\"om metric.
\end{itemize}

\subsection{A remaining degenerate branch}

Two distinct critical couplings arise in this analysis, of a fundamentally different nature: only the second one, worked out explicitly below, is resummable into a genuine new solution.

Equations~\eqref{eq:exponent_a}--\eqref{eq:rho_general} are singular whenever $u\equiv2\kappa\lambda(1+w_2)-1=0$, i.e.\ at the sector-dependent value $\lambda=\lambda_\ast(w_2)\equiv\big[2\kappa(1+w_2)\big]^{-1}$ (e.g.\ $\kappa\lambda_\ast=1/2,\,3/8,\,1$ for dust, radiation, and the dark-energy-like case, respectively). Unlike the branch worked out explicitly below, this is not simply a marginal power law: Eq.~\eqref{eq:rho_ode} shows that the coefficient $2(1+w_2)/\Xi$ itself diverges as $u\to0$, so at $\lambda=\lambda_\ast(w_2)$ exactly the $\theta\theta$ equation degenerates to the purely algebraic condition $w_2\rho=\lambda_\ast R$, which admits only $\rho\equiv0$ or an extra constraint among $(\lambda,w_2,\kappa)$, rather than a genuine one-parameter family of regular profiles. We therefore do not attempt a resummation of this more severe degeneracy here. This branch is, in any case, physically inert: since $\kappa\lambda_\ast(w_2)=[2(1+w_2)]^{-1}>1/4$ for every $w_2<1$ -- in particular for all three fiducial sectors considered in this work -- $\lambda_\ast(w_2)$ always lies beyond the common upper edge $\kappa\lambda=1/4$ of the energy-condition windows derived in Sec.~\ref{sec:curvature}, and hence strictly outside the physically admissible range of $\kappa\lambda$ used throughout this paper.

A second, genuinely removable degenerate branch occurs instead where the mass-function exponent becomes marginal, $a(\lambda,w_2)=-1$, equivalently where the fluid density reduces to the critical inverse-cube profile $\rho\propto r^{-3}$. Solving $a(\lambda,w_2)=-1$ in Eq.~\eqref{eq:exponent_a} gives the sector-dependent critical coupling
\begin{equation}\label{eq:lambda_c}
\kappa\lambda_c(w_2)=\frac{2w_2-1}{2(1+w_2)},\qquad\text{i.e.}\qquad u_c(w_2)\equiv2\kappa\lambda_c(1+w_2)-1=-2(1-w_2),
\end{equation}
numerically $\kappa\lambda_c=-\tfrac12,\,-\tfrac18,\,-2$ for dust, radiation, and the dark-energy-like sector, respectively -- as we verify in Sec.~\ref{sec:curvature} below, this is exactly the lower edge of each sector's energy-condition window, where the prefactor $S(\lambda,w_2)$ of Eq.~\eqref{eq:rho_general} vanishes at fixed $K$. This is not a coincidence: the mass integral that produces $m(r)$ from $\rho(r)\propto r^{a-2}$ carries an overall factor $1/(a+1)$, so that the amplitude $S$ at fixed $K$ is itself proportional to $(a+1)$ and vanishes precisely where $a\to-1$. Holding $K$ finite therefore yields only the trivial limit $\rho\to0$ (a bare Rastall-dressed Reissner--Nordstr\"om spacetime with shifted mass $M+K/2$); the genuinely new, nontrivial solution requires instead the compensating double-scaling limit worked out below.

\paragraph*{Resummation.} Writing $\kappa\lambda=\kappa\lambda_c(w_2)+\delta$ and substituting into Eq.~\eqref{eq:exponent_a}, one finds, to leading order as $\delta\to0$,
\begin{equation}\label{eq:aplus1}
a(\lambda,w_2)+1\ \simeq\ \frac{1+w_2}{1-w_2}\,\delta\qquad(w_2\neq1),
\end{equation}
so the exponent of the mass function in Eq.~\eqref{eq:mass_function} vanishes linearly in $\delta$. Expanding $r^{a+1}=1+(a+1)\ln r+\mathcal{O}[(a+1)^2]$ in Eq.~\eqref{eq:mass_function}, and holding fixed and finite
\begin{equation}\label{eq:Kstar}
K_\star\equiv\lim_{\delta\to0}K(\delta)\,\big[a(\lambda,w_2)+1\big],\qquad
M_\star\equiv\lim_{\delta\to0}\Big(M+\frac{K}{2}\Big),
\end{equation}
as $K\to\infty$ and (in compensation) $M\to-\infty$, the remaining term $K(a+1)^2=\big[K(a+1)\big](a+1)=\mathcal{O}(K_\star\,\delta)\to0$ drops out identically, and Eq.~\eqref{eq:mass_function} resums to
\begin{equation}\label{eq:m_log}
m(r)\ \longrightarrow\ M_\star+\frac{K_\star}{2}\,\ln r .
\end{equation}
Correspondingly, the metric function \eqref{eq:f_final} resums to
\begin{equation}\label{eq:f_log}
f(r)\ \longrightarrow\ 1+\frac{Q^2}{r^2}-\frac{2M_\star}{r}-\frac{K_\star}{r}\,\ln\!\left(\frac{r}{r_1}\right),
\end{equation}
for an arbitrary reference length $r_1$, whose choice merely redefines $M_\star\to M_\star+\tfrac12K_\star\ln r_1$ and carries no physical content. Applying the same double-scaling limit directly to the prefactor $S(\lambda,w_2)$ of Eq.~\eqref{eq:rho_general} -- using $u\to u_c(w_2)=-2(1-w_2)$ and $4\kappa\lambda-1\to4\kappa\lambda_c(w_2)-1=3(w_2-1)/(1+w_2)$ -- gives the companion density profile
\begin{equation}\label{eq:rho_log}
\rho(r)\ \longrightarrow\ \frac{K_\star}{\kappa\,\Xi_c(w_2)}\,r^{-3},\qquad
\Xi_c(w_2)\equiv\Xi\big(\lambda_c,w_2\big)=\frac{2(1+w_2)}{3},
\end{equation}
with $p_1=-\rho$, $p_2=w_2\rho$ as usual. One checks directly that this reproduces exactly the amplitude implied by the metric-side resummation \eqref{eq:m_log}, confirming that the two limits (of the metric and of the fluid) are mutually consistent. Explicitly, $\Xi_c=2/3,\,8/9,\,1/3$ for dust, radiation, and the dark-energy-like sector, so that
\begin{align}
\rho(r)&\to\frac{3K_\star}{2\kappa}\,r^{-3}\qquad\text{(dust)},\\
\rho(r)&\to\frac{9K_\star}{8\kappa}\,r^{-3}\qquad\text{(radiation)},\\
\rho(r)&\to\frac{3K_\star}{\kappa}\,r^{-3}\qquad\text{(dark-energy-like)}.
\end{align}
This logarithmic branch is thus a genuine, nontrivial member of the charged, Rastall-dressed Cho--Kim family, sitting exactly at the threshold beyond which the ordinary power-law fluid would violate the relevant energy condition. Its central singularity is not removed by the resummation: from Eq.~\eqref{eq:Ricci_general}, $R(r)=K(a+1)(a+2)r^{a-2}\to K_\star\,r^{-3}$ as $a\to-1$, which still diverges as $r\to0$, consistent with the generic conclusion of Sec.~\ref{sec:curvature}.

More interesting is the independent branch $\kappa\lambda=1/4$ flagged by Toshmatov et al.\ \cite{Toshmatov2023}: there, the density prefactor in Eq.~\eqref{eq:rho_general} vanishes identically, for any $w_2$, because of the explicit factor $(4\kappa\lambda-1)$ in its numerator. In other words, our explicit two-sector solution shows independently that the critical branch $\kappa\lambda=1/4$ admits no non-trivial Cho--Kim fluid at all ($\rho\equiv0$) once a charge is present -- a direct, solution-level corroboration of the obstruction proved more generally in Ref.~\cite{Toshmatov2023}.

\section{Curvature Invariants, Horizon Structure, and Energy Conditions}\label{sec:curvature}

Having obtained the closed-form metric function \eqref{eq:f_final},
\begin{equation}
f(r)=1-\frac{2M}{r}+\frac{Q^2}{r^2}-K\,r^{a(\lambda,w_2)},
\end{equation}
we now examine the curvature singularity structure, the horizon content, and the energy-condition budget of this charged, Rastall-dressed, Cho--Kim black hole. Throughout, $a\equiv a(\lambda,w_2)$ denotes the exponent of Eq.~\eqref{eq:exponent_a}, with the three fiducial values $a_{\rm dust}$, $a_{\rm rad}$, and $a_{\rm DE}$ given in Eq.~\eqref{eq:a_sectors}; since $a$, the density profile, and every formula below depend on $\lambda$ only through the dimensionless combination $\kappa\lambda$, we keep it written out explicitly rather than abbreviating it, so as not to clash with the photon-trajectory label $\gamma$ used in the Gauss--Bonnet construction of Sec.~\ref{sec:weak_deflection}.

\subsection{Curvature invariants}

For any metric of the form \eqref{eq:metric}, with $g_{tt}g_{rr}=-1$, the Ricci scalar, the squared Ricci tensor, and the Kretschmann scalar reduce to closed expressions in $f(r)$ and its derivatives. Evaluating these on \eqref{eq:f_final} gives, after simplification,
\begin{equation}\label{eq:Ricci_general}
R(r)=K(a+1)(a+2)\,r^{a-2},
\end{equation}
\begin{equation}\label{eq:Ric2_general}
R_{ab}R^{ab}=\frac{4Q^4}{r^8}-2KQ^2(a-2)(a+1)\,r^{a-6}+\frac{1}{2}K^2\big(a^4+2a^3+5a^2+8a+4\big)\,r^{2a-4},
\end{equation}
\begin{align}\label{eq:Kretschmann_general}
R_{abcd}R^{abcd}=\;&\frac{48M^2}{r^6}-\frac{96MQ^2}{r^7}+\frac{56Q^4}{r^8}
+8KM(a-1)(a-2)\,r^{a-5}\nonumber\\
&-4KQ^2(3a-1)(a-2)\,r^{a-6}
+K^2\big(a^4-2a^3+5a^2+4\big)\,r^{2a-4}.
\end{align}
Equations \eqref{eq:Ricci_general}--\eqref{eq:Kretschmann_general} were verified by direct tensorial computation to be exact for arbitrary $a$, and consistently reduce to the textbook Reissner--Nordstr\"om invariants at $K=0$, since $R(r)$ is sourced exclusively by the fluid term and vanishes identically whenever $K\to0$, for any $\lambda$ (cf.\ the limit checks of Sec.~\ref{sec:field_eqs}).

\paragraph*{Behaviour at $r\to0$.} Comparing the exponents appearing in Eq.~\eqref{eq:Kretschmann_general} ($-8,\,a-6,\,a-5,\,2a-4$ for the $Q^4$, $KQ^2$, $KM$, and $K^2$ pieces, respectively), the charge term $56Q^4/r^8$ is the most singular contribution as $r\to0$ whenever $a>-2$, a condition satisfied by all three fiducial sectors over the range of $\kappa\lambda$ considered below ($a_{\rm dust},a_{\rm rad},a_{\rm DE}\in(-1,2)$ for $|\kappa\lambda|\lesssim0.1$). The central singularity is therefore generically of the same $r^{-8}$ Reissner--Nordstr\"om type found for $K=0$, now dressed by subleading, $\lambda$- and $K$-dependent corrections. For sufficiently negative $a$ (strongly ``phantom-like'' sectors, not realized by any of the three fiducial cases here), the fluid term $K^2 r^{2a-4}$ would instead dominate the central singularity.

In particular, even at $M=0$ and $w_2=-1$ -- the isotropic limit of Sec.~\ref{sec:field_eqs} -- the
Kretschmann invariant retains the $56Q^4/r^8$ contribution from the
Maxwell field, so the central singularity persists for any $Q\neq0$.
Full regularity in the isotropic sector is recovered here only in the
further limit $Q\to0$.

\paragraph*{Behaviour at $r\to\infty$ and asymptotic flatness.} Every invariant in Eqs.~\eqref{eq:Ricci_general}--\eqref{eq:Kretschmann_general} decays at large $r$ if and only if $a<2$: the mass and charge terms always decay ($r^{-6},r^{-7},r^{-8}$), so the large-$r$ behaviour is controlled entirely by the sign of the fluid-term exponents $a-2$ (Ricci scalar), $2a-4$ (Ricci$^2$ and Kretschmann). At the critical value $a=2$ the Ricci scalar freezes to the nonzero constant $R=12K$, signalling an asymptotic (anti-)de Sitter-like core of constant curvature; for $a>2$ the spacetime is non-asymptotically flat and all three invariants diverge as $r\to\infty$. 

We return to the practical consequences of this threshold for the dark-energy-like sector below; as before, $\rho\equiv0$ on the $\kappa\lambda=1/4$ branch, so all invariants reduce there to their $K=0$ forms.

\subsection{Horizon structure}

Horizons are the positive roots of $f(r)=0$, i.e.
\begin{equation}\label{eq:horizon_eq}
r^2-2Mr+Q^2-K\,r^{\,2+a}=0.
\end{equation}
Because $Q\neq0$, Eq.~\eqref{eq:horizon_eq} always admits, for sufficiently small $K$, a near-origin root close to the inner Reissner--Nordstr\"om horizon $r_-\simeq M-\sqrt{M^2-Q^2}$: at such small $r$ the fluid term $Kr^{2+a}$ is subdominant to $Q^2$ whenever $a>-2$, so the innermost horizon is essentially fixed by $M$ and $Q$ alone and is only weakly sensitive to $(\lambda,K)$. An outer, genuinely black-hole horizon then appears further out, shifted relative to the pure Reissner--Nordstr\"om value $r_+=M+\sqrt{M^2-Q^2}$ by the fluid term.

\paragraph*{The dust horizon equation beyond $\lambda=0$.} Recall from Eq.~\eqref{eq:a_sectors} that $a_{\rm dust}=4\kappa\lambda/(1-2\kappa\lambda)$ vanishes only in the strict general-relativistic limit $\lambda=0$; for any $\lambda\neq0$ the Rastall dust sector is not $r$-independent, and dust and the Rastall coupling genuinely mix. Consequently, the naive quadratic ansatz
\begin{equation}
r_{+,\rm dust}\Big|_{\lambda=0}=\frac{M+\sqrt{M^2-(1-K)Q^2}}{1-K}
\end{equation}
(an RN-type closed form sometimes assumed by direct analogy with the uncharged, $\lambda=0$ limit) is valid only at $\lambda=0$, where $a_{\rm dust}=0$ and Eq.~\eqref{eq:horizon_eq} truly collapses to $(1-K)r^2-2Mr+Q^2=0$; for generic $\lambda$ the dust horizon equation is transcendental in $r$ and must be solved numerically -- just as for the radiation and dark-energy-like sectors in Sec.~\ref{sec:field_eqs}.

\begin{figure}[htbp]
\centering
\includegraphics[width=\textwidth]{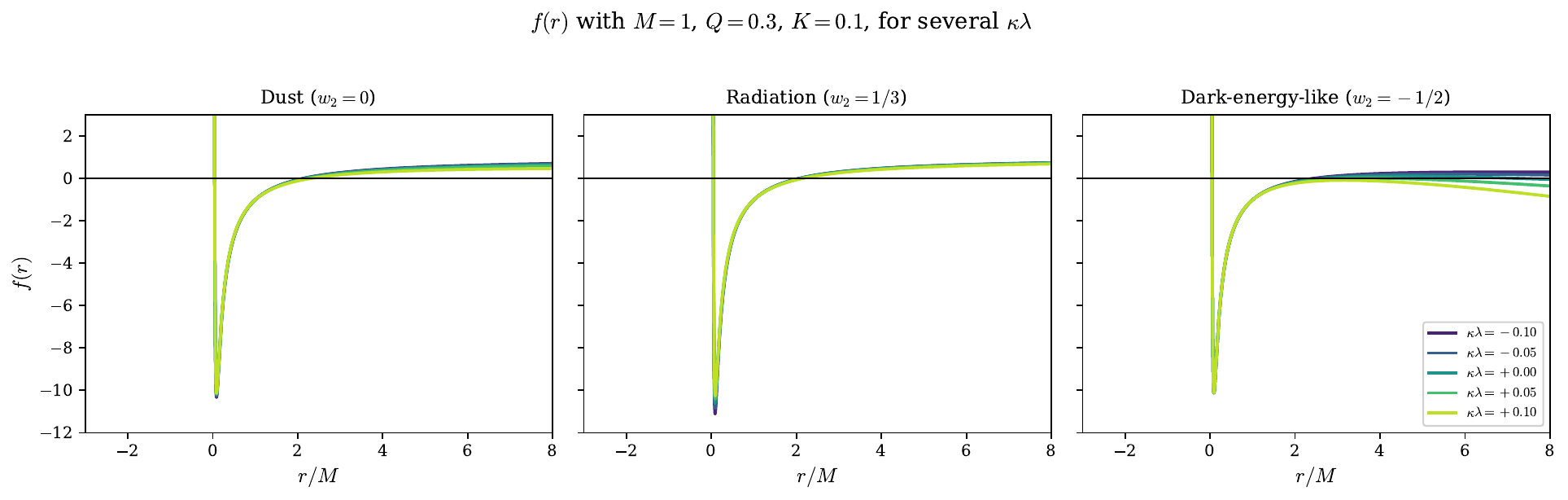}
\caption{\footnotesize $f(r)$ for $M=1$, $Q=0.3$, $K=0.1$, and several values of $\kappa\lambda$, for the dust, radiation, and dark-energy-like sectors.}
\label{fig:horizons}
\end{figure}

\paragraph*{Numerical horizon structure.} Figure~\ref{fig:horizons} shows $f(r)$ for $M=1$, $Q=0.3$, $K=0.1$, and several values of $\kappa\lambda\in[-0.10,0.10]$, obtained by direct numerical evaluation of Eq.~\eqref{eq:f_final} with the sector-specific exponents of Sec.~\ref{sec:field_eqs}. For radiation, exactly two horizons persist throughout this range, with the inner root essentially pinned near the Reissner--Nordstr\"om value ($r_-\approx0.046$ for these parameters) while the outer horizon moves outward as $\kappa\lambda$ increases. Dust behaves identically for $\kappa\lambda\leq0$ (and on the black-hole scale $r\lesssim5$ shown in Fig.~\ref{fig:horizons}), whereas for $\kappa\lambda>0$ ($a_{\rm dust}>0$) an additional, distant cosmological-type horizon enters at very large radii (reaching $r\simeq96$ at $\kappa\lambda=0.10$, consistent with the $f(r_O)<0$ cutoff encountered at $r_O=100\,M$ in Secs.~\ref{sec:null_geodesics} and~\ref{sec:weak_deflection}). (The complementary dependence on the charge itself, at fixed $\kappa\lambda$, is shown below in Fig.~\ref{fig:horizons_Q}.)

\begin{figure}[htbp]
\centering
\includegraphics[width=0.62\textwidth]{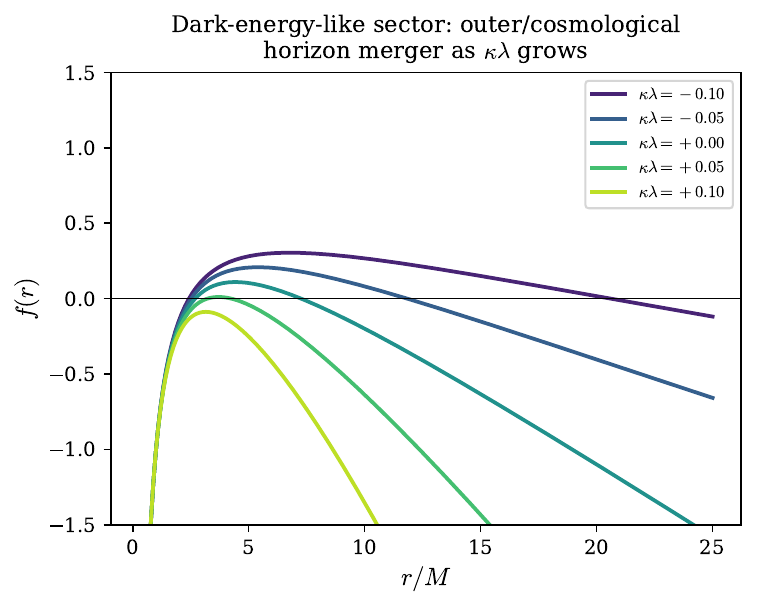}
\caption{\footnotesize Merger and disappearance of the outer and cosmological-type horizons in the dark-energy-like sector ($M=1$, $Q=0.3$, $K=0.1$) as $\kappa\lambda$ increases, merging at the Nariai-type threshold $\kappa\lambda_\ast\simeq0.056$.}
\label{fig:DE_merger}
\end{figure}

The dark-energy-like sector is qualitatively richer. For $\kappa\lambda\lesssim0$ we find three positive roots: the usual inner and outer black-hole horizons, plus a third, large-$r$ ``cosmological'' horizon beyond which $f(r)<0$ again. As $\kappa\lambda$ increases toward the asymptotic-flatness threshold identified above ($a_{\rm DE}\to2$ as $\kappa\lambda\to1$), the outer and cosmological horizons approach one another and merge into a single degenerate root at a sector-dependent, Nariai-type threshold $\kappa\lambda_\ast\simeq0.056$ (at these fiducial values), then disappear altogether, as shown in Fig.~\ref{fig:DE_merger}: for $\kappa\lambda=0.10$ ($a_{\rm DE}\simeq1.33$) only the inner horizon survives, and $f(r)<0$ for all larger $r$, so that no static exterior region extends to infinity. This is the direct curved-spacetime analogue of the Nariai-type horizon merger familiar from Schwarzschild--de Sitter black holes once the cosmological term becomes too strong, with direct consequences for the shadow and strong-lensing analyses of Secs.~\ref{sec:null_geodesics} and \ref{sec:strong_lensing} below.

\paragraph*{Effect of the charge.} Figure~\ref{fig:horizons_Q} complements Fig.~\ref{fig:horizons} by fixing $\kappa\lambda=0$ -- the Rastall-neutral point at which the dust horizon equation collapses to the exact quadratic $(1-K)r^2-2Mr+Q^2=0$ -- and $K=0.1$ as before, while varying $Q$ itself from the fiducial value $Q=0.3$ used throughout this paper up to and beyond extremality. In every sector the inner and outer horizons approach one another as $Q$ increases and merge into a single degenerate root at a sector-dependent extremal charge, beyond which $f(r)>0$ for all $r>0$ and the solution describes a (locally) naked singularity, exactly as in Reissner--Nordstr\"om. For dust, the quadratic form above gives this extremal charge in closed form,
\begin{equation}\label{eq:Qext_dust}
Q_{\rm ext}=\frac{M}{\sqrt{1-K}},
\end{equation}
which reduces to the bare Reissner--Nordstr\"om value $Q_{\rm ext}=M$ at $K=0$ and evaluates to $Q_{\rm ext}\simeq1.054$ at $K=0.1$; the radiation sector merges numerically at $Q_{\rm ext}\simeq1.051$, close to the dust value. The dark-energy-like sector is again richer: its inner and outer black-hole-type horizons merge and disappear at $Q_{\rm ext}\simeq1.065$, but the additional large-$r$ cosmological-type horizon identified in Fig.~\ref{fig:DE_merger} is essentially insensitive to $Q$ over this range and survives the merger, so that for $Q>Q_{\rm ext}$ the central singularity, although locally exposed, remains cloaked by this distant cosmological-type horizon rather than becoming a strictly global naked singularity. In all three sectors, the fluid term $K$ shifts the extremal charge slightly above its bare Reissner--Nordstr\"om value, a modest but genuine imprint of the Rastall-dressed Cho--Kim fluid on the charge-extremality condition.

\begin{figure}[htbp]
\centering
\includegraphics[width=\textwidth]{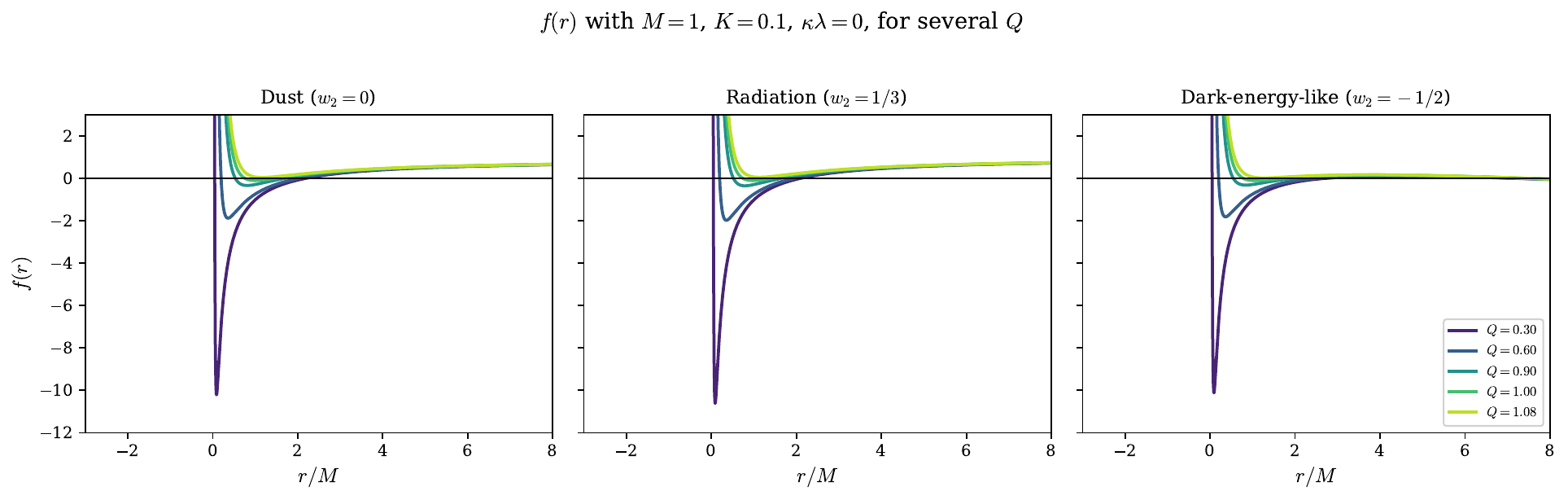}
\caption{\footnotesize $f(r)$ for $M=1$, $K=0.1$, $\kappa\lambda=0$, and several values of $Q$ from the fiducial $Q=0.3$ used throughout this paper up to beyond extremality, for the dust, radiation, and dark-energy-like sectors. As $Q$ increases, the inner and outer horizons merge and disappear at a sector-dependent extremal charge slightly above the bare Reissner--Nordstr\"om value $Q_{\rm ext}=M$ [Eq.~\eqref{eq:Qext_dust} for dust].}
\label{fig:horizons_Q}
\end{figure}
\subsection{Energy conditions}

Energy conditions constrain the total stress-energy tensor and remain an essential diagnostic of physical admissibility in both General Relativity \cite{Hawking:1973uf,Wald:1984rg} and its modifications \cite{Capozziello:2011et,Nojiri:2010wj}. The Maxwell sector, being traceless with $\kappa T^{\mu\,{\rm EM}}_{\ \,\nu}=-\tfrac{Q^2}{r^4}\,{\rm diag}(-1,-1,1,1)^{\mu}_{\ \nu}$, satisfies the null, weak, strong, and dominant energy conditions identically for any $Q$, as in standard Reissner--Nordstr\"om. The fluid sector is governed by Eq.~\eqref{eq:rho_general}, which we write compactly as
\begin{equation}\label{eq:rho_sectors}
\begin{aligned}
&\rho(r)=S(\lambda,w_2)\,r^{a-2}, 
\qquad p_1=-\rho, \qquad
p_2=p_3=w_2\,\rho, \\
& S(\lambda,w_2)\equiv
-\frac{K(4\kappa\lambda-1)\big[2\kappa\lambda(1+w_2)-2w_2+1\big]}
{\kappa\big[2\kappa\lambda(1+w_2)-1\big]^2}.
\end{aligned}
\end{equation}
The radial NEC and DEC are saturated identically, $\rho+p_1=0$ and $\rho-|p_1|=0$, since $p_1=-\rho$ is enforced by staticity regardless of the gravity sector. The remaining combinations are
\begin{equation}
\begin{aligned}
\rho+p_{2,3}=&(1+w_2)\,S\,r^{a-2},\qquad
\rho+\sum_i p_i=2w_2\,S\,r^{a-2},\qquad\\&
\rho-|p_{2,3}|=S\,r^{a-2}\big(1-|w_2|\big)\ \ (\text{for }S\geq0),
\end{aligned}
\end{equation}
so that the full set of conditions reduces to simple algebraic sign requirements on $S(\lambda,w_2)$:
\begin{itemize}
\item \textbf{NEC}$_{\rm tang}$: $(1+w_2)\,S\geq0$;
\item \textbf{SEC}: $w_2\,S\geq0$ together with NEC;
\item \textbf{DEC}: $S\geq0$ together with $|w_2|\leq1$;
\item \textbf{WEC}: $\rho\geq0 \Leftrightarrow S\geq0$, together with NEC.
\end{itemize}
Evaluating $S(\lambda,w_2)$ at the three fiducial values of $w_2$ gives
\begin{equation}
\begin{aligned}
S_{\rm dust}=\frac{K(2\kappa\lambda+1)(1-4\kappa\lambda)}{\kappa(2\kappa\lambda-1)^2}&,\qquad
S_{\rm rad}=\frac{3K(1-4\kappa\lambda)(8\kappa\lambda+1)}{\kappa(8\kappa\lambda-3)^2},\\&
S_{\rm DE}=\frac{K(\kappa\lambda+2)(1-4\kappa\lambda)}{\kappa(\kappa\lambda-1)^2},
\end{aligned}
\end{equation}
each reduces correctly, as $\kappa\lambda\to0$, to the General-Relativistic Cho--Kim values $K/\kappa$, $K/3\kappa$, $2K/\kappa$ for dust, radiation, and the dark-energy-like case, respectively, in agreement with \cite{badia2023shadow}.

\begin{figure}[htbp]
\centering
\includegraphics[width=0.62\textwidth]{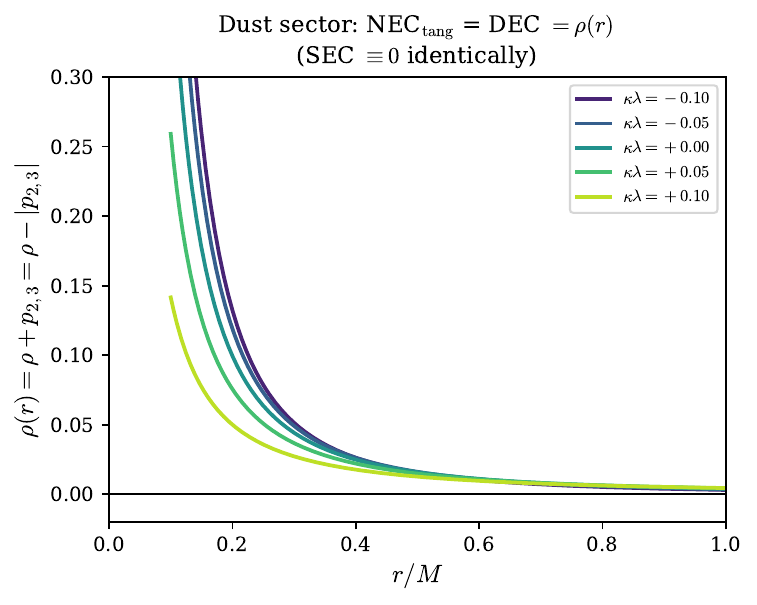}
\caption{\footnotesize Dust sector: $\rho(r)=\rho+p_{2,3}=\rho-|p_{2,3}|$ for $K=0.1$ and several values of $\kappa\lambda\in[-\tfrac12,\tfrac14]$; the SEC vanishes identically.}
\label{fig:EC_dust}
\end{figure}

\textbf{Dust ($w_2=0$).} Here $p_2\equiv0$, so $\rho+p_{2,3}=\rho-|p_{2,3}|=\rho(r)$ and $\rho+\sum_ip_i=0$ identically: the SEC is saturated for any $(\lambda,K)$. The only non-trivial requirement is $\rho\geq0$, i.e. $S_{\rm dust}\geq0$, equivalent to $(2\kappa\lambda+1)(1-4\kappa\lambda)\geq0$, i.e. $-\tfrac12\leq\kappa\lambda\leq\tfrac14$. Figure~\ref{fig:EC_dust} shows $\rho(r)$ for $K=0.1$ and several values of $\kappa\lambda$ in this allowed window: all curves remain non-negative, confirming that for dust, the NEC and DEC coincide with (and reduce to) positivity of the energy density.

Physically, every curve in Fig.~\ref{fig:EC_dust} decreases monotonically with $r$ and shows no sign change or divergence anywhere in the allowed window: the Rastall coupling only rescales the amplitude and the power-law slope of $\rho(r)$ through $a_{\rm dust}(\kappa\lambda)$, it does not introduce any new pathology (no extra zero, no change of sign) into the pressureless sector relative to its General-Relativistic counterpart.

\begin{figure}[htbp]
\centering
\includegraphics[width=\textwidth]{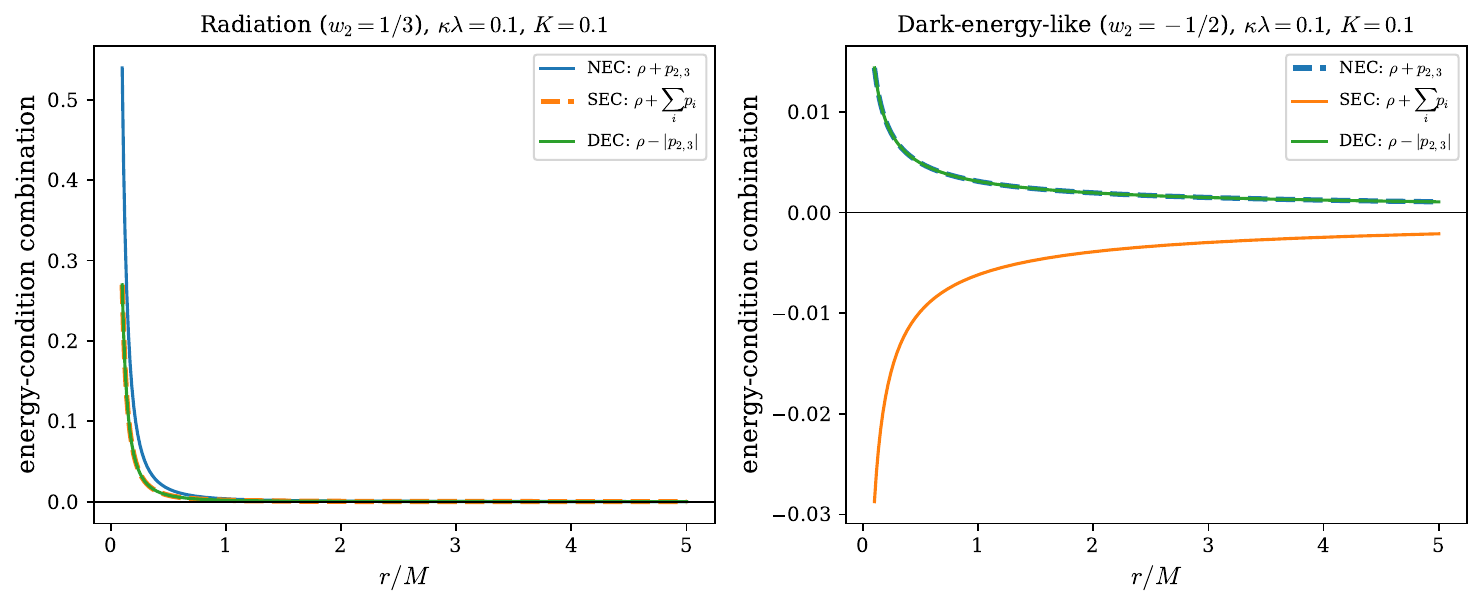}
\caption{\footnotesize Radiation (left) and dark-energy-like (right) sectors: $\rho+p_{2,3}$ (NEC), $\rho+\sum_ip_i$ (SEC), and $\rho-|p_{2,3}|$ (DEC) versus $r$, for $\kappa\lambda=0.1$ and $K=0.1$.}
\label{fig:EC_rad_DE}
\end{figure}

\textbf{Radiation ($w_2=1/3$).} Since $w_2>0$, both $(1+w_2)$ and $w_2$ are positive, so NEC, SEC, and DEC all reduce to the single condition $S_{\rm rad}\geq0$, i.e. $(1-4\kappa\lambda)(8\kappa\lambda+1)\geq0$, i.e. $-\tfrac18\leq\kappa\lambda\leq\tfrac14$: within this window all three combinations are satisfied pointwise, as illustrated in the left panel of Fig.~\ref{fig:EC_rad_DE}.

\textbf{Dark-energy-like ($w_2=-1/2$).} Here $1+w_2=\tfrac12>0$ while $w_2=-\tfrac12<0$: whenever $S_{\rm DE}>0$ (i.e. $-2\leq\kappa\lambda\leq\tfrac14$), the NEC and DEC are satisfied pointwise, but $\rho+\sum_ip_i=2w_2S_{\rm DE}\,r^{a-2}<0$, so the SEC is generically violated throughout the physically admissible range. This is illustrated in the right panel of Fig.~\ref{fig:EC_rad_DE}, where the SEC curve is negative while the NEC and DEC curves remain positive.

The contrast between the two panels of Fig.~\ref{fig:EC_rad_DE} is a direct, model-independent consequence of the sign of $w_2$ rather than of the Rastall coupling itself: a positive equation-of-state index (radiation, $w_2=1/3$) adds constructively to every energy-density combination, so NEC, SEC, and DEC all stay positive together, whereas a negative index (dark-energy-like, $w_2=-1/2$) necessarily flips the sign of $\rho+\sum_ip_i=2w_2S\,r^{a-2}$ while leaving $\rho+p_{2,3}=(1+w_2)S\,r^{a-2}>0$ untouched -- so the SEC violation illustrated in the right panel would persist even in the General-Relativistic limit $\kappa\lambda\to0$, and is a property of the Cho--Kim fluid itself, not an artifact of Rastall gravity (as before, every condition is trivially satisfied on the $\kappa\lambda=\tfrac14$ branch, where $\rho\equiv0$).

Having established the geometric and causal structure of the spacetime -- its curvature singularities, its horizon content, and the physical admissibility of its matter sector -- we now turn to its null-geodesic structure and optical properties.

\section{Null Geodesics, Photon Sphere, and Black-Hole Shadow}\label{sec:null_geodesics}

This section examines null geodesic motion in the charged, Rastall-dressed, Cho--Kim black hole spacetime of Sec.~\ref{sec:field_eqs}, with metric function $f(r)$ given in Eq.~\eqref{eq:f_final}. We focus on how the Rastall coupling $\lambda$, the fluid amplitude $K$, and the electric charge $Q$ jointly shape the photon sphere and the black-hole shadow -- two of the principal optical fingerprints confronted with Event Horizon Telescope data in Secs.~\ref{sec:weak_deflection},~\ref{sec:strong_lensing} and~\ref{sec:analysis} below \cite{Afrin:2021wlj,Kumar:2020,Ali:2024ssf,ali2026parameter}. We adopt the standard Lagrangian approach to null geodesics in static, spherically symmetric spacetimes \cite{Al-Badawi2026,ALBADAWI2025185,Al-Badawi2023}.

For the metric \eqref{eq:metric}, the Lagrangian density governing geodesic motion in the equatorial plane $\theta=\pi/2$ reads
\begin{equation}
\mathcal{L}=\frac12\left[-f(r)\left(\frac{dt}{d\tau}\right)^2+\frac1{f(r)}\left(\frac{dr}{d\tau}\right)^2+r^2\left(\frac{d\phi}{d\tau}\right)^2\right],\label{eq:geo_lagrangian}
\end{equation}
with $\tau$ an affine parameter. Staticity and spherical symmetry supply two Killing vector fields, and hence two conserved quantities, the energy $\mathrm{E}$ and the angular momentum $\mathrm{L}$ of the test particle,
\begin{equation}
\mathrm{E}=f(r)\,\frac{dt}{d\tau},\qquad \mathrm{L}=r^2\,\frac{d\phi}{d\tau}.\label{eq:geo_conserved}
\end{equation}
Substituting Eq.~\eqref{eq:geo_conserved} into Eq.~\eqref{eq:geo_lagrangian} gives the radial equation of motion
\begin{equation}
\left(\frac{dr}{d\tau}\right)^2+V_{\rm eff}(r)=\mathrm{E}^2,\label{eq:geo_radial}
\end{equation}
with effective potential
\begin{equation}
V_{\rm eff}(r)=\left(\varepsilon+\frac{\mathrm{L}^2}{r^2}\right)f(r)=\left(\varepsilon+\frac{\mathrm{L}^2}{r^2}\right)\left(1-\frac{2M}{r}+\frac{Q^2}{r^2}-K\,r^{a}\right),\label{eq:geo_Veff}
\end{equation}
where $a\equiv a(\lambda,w_2)$ is the sector-dependent exponent of Eq.~\eqref{eq:exponent_a}, and $\varepsilon=0,1$ for null and timelike geodesics, respectively.

\subsection{Effective radial force on photons}

Setting $\varepsilon=0$ in Eq.~\eqref{eq:geo_Veff}, the effective potential governing photon trajectories is
\begin{equation}
V_{\rm eff}(r)=\frac{\mathrm{L}^2}{r^2}\left(1-\frac{2M}{r}+\frac{Q^2}{r^2}-K\,r^{a}\right).\label{eq:Veff_null}
\end{equation}
The associated effective radial force, $\mathrm{F}_{\rm ph}=-\tfrac12\,dV_{\rm eff}/dr$, follows as
\begin{equation}
\mathrm{F}_{\rm ph}=\frac{\mathrm{L}^2}{r^3}\left[1-\frac{3M}{r}+\frac{2Q^2}{r^2}-\frac{K(2-a)}{2}\,r^{a}\right].\label{eq:Fph_general}
\end{equation}
As expected, Eq.~\eqref{eq:Fph_general} reduces to the Reissner--Nordstr\"om, Schwarzschild, and charged Cho--Kim \cite{badia2023shadow} forces in the respective limits $K\to0$, $Q\to0$, and $\lambda\to0$ (cf.\ Sec.~\ref{sec:field_eqs}), with the mass and charge terms completely insensitive to $\lambda$, all of the Rastall-and-fluid physics being carried by the single term $K(2-a)r^{a}/2$ (Sec.~\ref{sec:field_eqs}).

Table~\ref{tab:Fph} lists $\mathrm{F}_{\rm ph}$ for the three equation-of-state sectors considered throughout this work, obtained by substituting the sector-specific exponents of Sec.~\ref{sec:field_eqs} into Eq.~\eqref{eq:Fph_general}.

\begin{table*}[htbp]
\centering
\begin{tabular}{|l|l|}
\hline
\textbf{Case} & \textbf{Effective radial force} \\
\hline
$w_2=0$ (Dust) &
$\dfrac{\mathrm{L}^2}{r^3}\left[1-\dfrac{3M}{r}+\dfrac{2Q^2}{r^2}-\dfrac{K(1-4\kappa\lambda)}{1-2\kappa\lambda}\,r^{\frac{4\kappa\lambda}{1-2\kappa\lambda}}\right]$ \\[8pt]
\hline
$w_2=1/3$ (Radiation) &
$\dfrac{\mathrm{L}^2}{r^3}\left[1-\dfrac{3M}{r}+\dfrac{2Q^2}{r^2}-\dfrac{4K(4\kappa\lambda-1)}{8\kappa\lambda-3}\,r^{\frac{2(1-8\kappa\lambda)}{8\kappa\lambda-3}}\right]$ \\[8pt]
\hline
$w_2=-1/2$ (Dark-energy-like) &
$\dfrac{\mathrm{L}^2}{r^3}\left[1-\dfrac{3M}{r}+\dfrac{2Q^2}{r^2}-\dfrac{K(1-4\kappa\lambda)}{2(1-\kappa\lambda)}\,r^{\frac{1+2\kappa\lambda}{1-\kappa\lambda}}\right]$ \\[8pt]
\hline
\end{tabular}
\caption{Effective radial force $\mathrm{F}_{\rm ph}$ for the three equation-of-state sectors, from Eq.~\eqref{eq:Fph_general} with the exponents of Sec.~\ref{sec:field_eqs}. All three reduce to the charged Cho--Kim (Bad\'{\i}a--Eiroa) result at $\lambda=0$, and to Reissner--Nordstr\"om at $K=0$.}
\label{tab:Fph}
\end{table*}

\subsection{Photon sphere}

Circular null geodesics satisfy $\dot r=\ddot r=0$, equivalently $\mathrm{F}_{\rm ph}(r_{\rm ph})=0$, i.e.\ $2f(r_{\rm ph})=r_{\rm ph}f'(r_{\rm ph})$. From Eq.~\eqref{eq:Fph_general}, the photon sphere radius $r_{\rm ph}$ solves
\begin{equation}
r^2-3Mr+2Q^2-\frac{K(2-a)}{2}\,r^{a+2}=0.\label{eq:photonsphere_general}
\end{equation}
Eq.~\eqref{eq:photonsphere_general} is transcendental in $r$ for generic, non-integer $a(\lambda,w_2)$ and must generally be solved numerically, exactly as the horizon equation of Sec.~\ref{sec:curvature}. This includes the dust sector for any $\lambda\neq0$ -- since $a_{\rm dust}$ vanishes only at $\lambda=0$ (Eq.~\eqref{eq:a_sectors}) -- so the dust photon-sphere equation is, like the radiation and dark-energy-like cases, genuinely transcendental away from $\lambda=0$.

\paragraph*{Small-$K$ expansion.} A closed-form approximate root can nonetheless be obtained for small $K$ by a standard perturbative expansion of Eq.~\eqref{eq:photonsphere_general} around its $K=0$ root (see~\ref{app:photonsphere}). Writing $r_{\rm ph}(K)=r_{(0)}+r_{(1)}K+\mathcal{O}(K^2)$ in Eq.~\eqref{eq:photonsphere_general}, the $\mathcal{O}(K^0)$ term fixes $r_{(0)}$ to the charged Reissner--Nordstr\"om--Rastall value
\begin{equation}
r_{(0)}=\frac{3M+\sqrt{9M^2-8Q^2}}{2},\label{eq:r0_photon}
\end{equation}
while the $\mathcal{O}(K^1)$ term gives
\begin{equation}
r_{(1)}=\frac{(2-a)\,r_{(0)}^{\,a+2}}{2\sqrt{9M^2-8Q^2}},\label{eq:r1_photon}
\end{equation}
so that
\begin{equation}
r_{\rm ph}(K)\approx r_{(0)}+\frac{(2-a)\,r_{(0)}^{\,a+2}}{2\sqrt{9M^2-8Q^2}}\,K+\mathcal{O}(K^2).\label{eq:photon_smallK}
\end{equation}
Equation~\eqref{eq:photon_smallK}, with $a\to a(\lambda,w_2)$, holds uniformly across all three sectors, and reduces at $Q=0$ to $r_{\rm ph}(K)\approx3M+\tfrac12(2-a)(3M)^{a+1}K$, the uncharged limit of the present construction.

\noindent\textbf{Case I: $w_2=0$ (Dust).} At $\lambda=0$ ($a_{\rm dust}=0$), Eq.~\eqref{eq:photonsphere_general} collapses exactly, for arbitrary $K$, to the quadratic
\begin{equation}
(1-K)r^2-3Mr+2Q^2=0\ \Longrightarrow\ r_{\rm ph}=\frac{3M+\sqrt{9M^2-8(1-K)Q^2}}{2(1-K)},\label{eq:photon_dust_GR}
\end{equation}
which reproduces exactly the closed form already anticipated, on independent grounds (the horizon equation), in Sec.~\ref{sec:curvature}. One checks directly that expanding Eq.~\eqref{eq:photon_dust_GR} in powers of $K$ reproduces Eq.~\eqref{eq:photon_smallK} at $a=0$; away from this value, Eq.~\eqref{eq:photon_dust_GR} survives only as the $K\to0$ limit of the small-$K$ expansion \eqref{eq:photon_smallK}.

\noindent\textbf{Case II: $w_2=1/3$ (Radiation).} Here $a_{\rm rad}=2(1-8\kappa\lambda)/(8\kappa\lambda-3)$ is non-integer for every $\lambda$, including $\lambda=0$ (where $a_{\rm rad}=-2/3$); unlike the dust sector, the radiation photon sphere equation is transcendental already in the strict General-Relativistic limit. No substitution renders Eq.~\eqref{eq:photonsphere_general} polynomial once $Q\neq0$, so we rely on the small-$K$ expansion \eqref{eq:photon_smallK} and on direct numerical root-finding away from the small-$K$ regime.

\noindent\textbf{Case III: $w_2=-1/2$ (Dark-energy-like).} At $\lambda=0$ ($a_{\rm DE}=1$), Eq.~\eqref{eq:photonsphere_general} reduces to the cubic
\begin{equation}
\frac{K}{2}\,r^3-r^2+3Mr-2Q^2=0,
\end{equation}
solvable in closed form via the Cardano formula, or perturbatively in $K$ via Eq.~\eqref{eq:photon_smallK} at $a=1$,
\begin{equation}
r_{\rm ph}(K)\approx r_{(0)}+\frac{r_{(0)}^{\,3}}{2\sqrt{9M^2-8Q^2}}\,K+\mathcal{O}(K^2)\qquad(\lambda=0).
\end{equation}
For $\lambda\neq0$, $a_{\rm DE}=(1+2\kappa\lambda)/(1-\kappa\lambda)$ remains generically non-integer, and Eq.~\eqref{eq:photon_smallK} is again the practical tool, supplemented by numerics beyond the small-$K$ regime.

\begin{figure}[htbp]
\begin{center}
\includegraphics[scale=0.28]{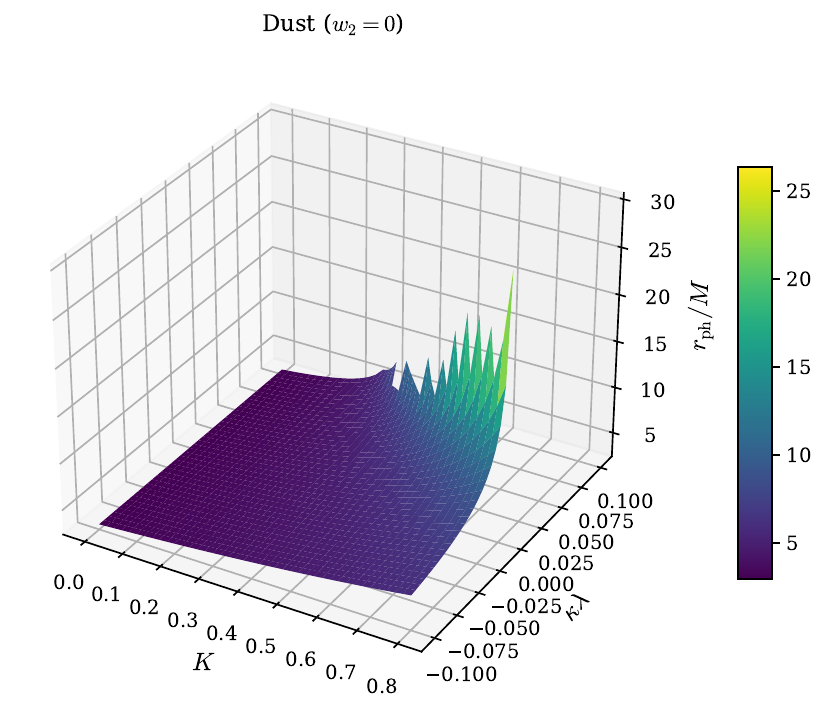}
\includegraphics[scale=0.28]{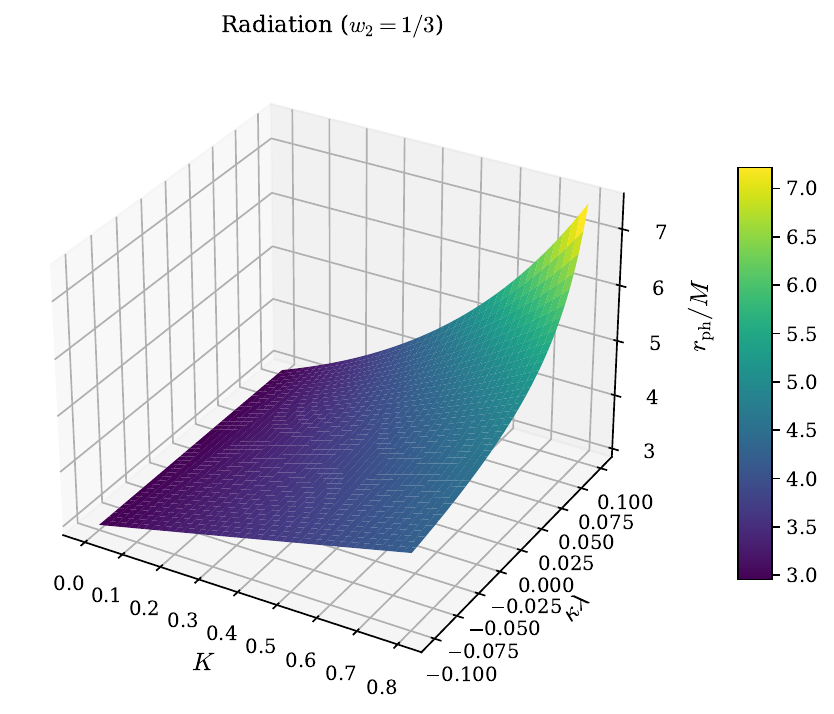}
\includegraphics[scale=0.28]{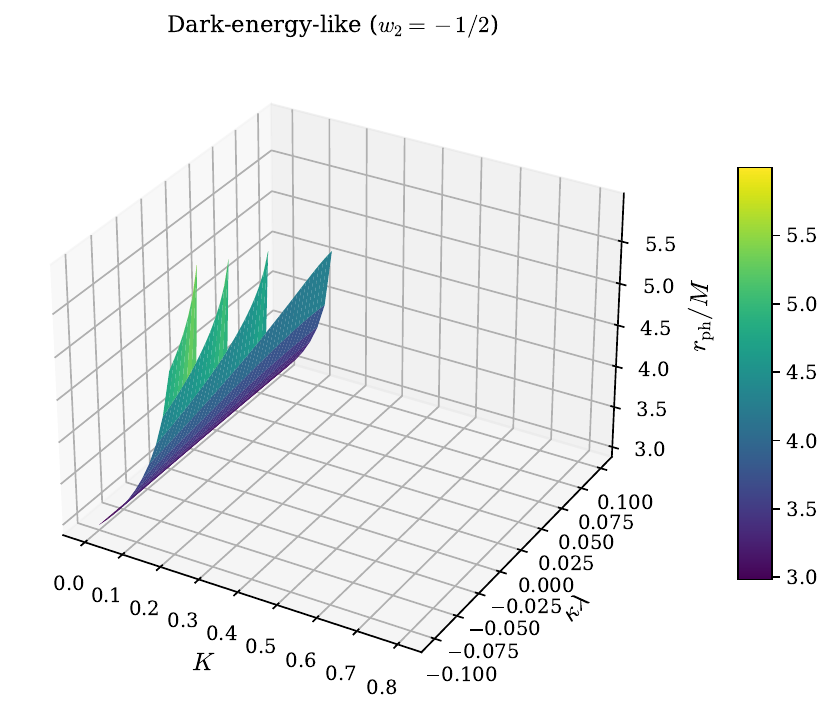}
\end{center}
\caption{\footnotesize Photon sphere radius $r_{\rm ph}$ as a function of $K$ and $\kappa\lambda$, for $M=1$ and $Q=0.3$, for dust (top), radiation (middle), and the dark-energy-like sector (bottom), obtained by numerically solving Eq.~\eqref{eq:photonsphere_general}. Increasing both $K$ and $\kappa\lambda$ widens the photon sphere.}
\label{fig:photonsphere_lambda}
\end{figure}

Figure~\ref{fig:photonsphere_lambda} shows the numerically obtained photon sphere radius as a function of $K$ and $\kappa\lambda$ for the three sectors, at fixed $M=1$ and $Q=0.3$. Increasing $K$ enlarges $r_{\rm ph}$ in every sector; increasing $\kappa\lambda$ has the same qualitative effect for dust and radiation, while for the dark-energy-like sector the photon sphere eventually ceases to exist as $\kappa\lambda$ approaches the horizon-merger threshold identified in Sec.~\ref{sec:curvature} (Fig.~\ref{fig:DE_merger}), beyond which no static exterior region -- and hence no photon sphere -- survives.

\subsection{Black-hole shadow}

The shadow of the black hole, as seen by a static observer at radial position $r_O$, has apparent angular radius
\begin{equation}
R_{\rm sh}=r_{\rm ph}\sqrt{\frac{f(r_O)}{f(r_{\rm ph})}}=r_{\rm ph}\sqrt{\frac{1-\dfrac{2M}{r_O}+\dfrac{Q^2}{r_O^2}-K\,r_O^{a}}{1-\dfrac{2M}{r_{\rm ph}}+\dfrac{Q^2}{r_{\rm ph}^2}-K\,r_{\rm ph}^{a}}}\,,\label{eq:shadow_general}
\end{equation}
as in \cite{Volker2022}. Because the fluid term $-Kr^{a}$ in $f(r)$ carries no overall non-asymptotic-flatness prefactor (Sec.~\ref{sec:field_eqs}), the distant-observer limit $r_O\to\infty$ of Eq.~\eqref{eq:shadow_general} hinges entirely on the sign of the exponent $a(\lambda,w_2)$: $f(r_O)\to1$ if $a<0$, $f(r_O)\to1-K$ at the marginal value $a=0$, and $f(r_O)$ diverges -- so that no static, asymptotically flat exterior exists, and no distant-observer shadow can be defined -- whenever $a>0$ and $K>0$. This is a strictly stronger condition than the curvature-decay threshold $a<2$ identified in Sec.~\ref{sec:curvature}.

\noindent\textbf{Case I: $w_2=0$ (Dust).} Within the standard window $\kappa\lambda\in[-0.10,0.10]$ used throughout this work, $a_{\rm dust}=4\kappa\lambda/(1-2\kappa\lambda)$ is negative for $\kappa\lambda<0$, positive for $\kappa\lambda>0$, and vanishes at $\lambda=0$. At $\lambda=0$,
\begin{equation}
R_{\rm sh}=r_{\rm ph}\sqrt{\frac{1-K}{1-\dfrac{2M}{r_{\rm ph}}+\dfrac{Q^2}{r_{\rm ph}^2}-K}}\,,\label{eq:shadow_dust_GR}
\end{equation}
the charged, Rastall-neutral reduction of Eq.~\eqref{eq:shadow_general} at $\lambda=0$. For $\kappa\lambda<0$ ($a_{\rm dust}<0$), the distant-observer limit exists and gives
\begin{equation}
R_{\rm sh}=\frac{r_{\rm ph}}{\sqrt{1-\dfrac{2M}{r_{\rm ph}}+\dfrac{Q^2}{r_{\rm ph}^2}-K\,r_{\rm ph}^{a_{\rm dust}}}}\,;
\end{equation}
for $\kappa\lambda>0$, by contrast, $a_{\rm dust}>0$ and the shadow is defined only for a finite observer distance $r_O$, through Eq.~\eqref{eq:shadow_general} directly.

\noindent\textbf{Case II: $w_2=1/3$ (Radiation).} Over the window $\kappa\lambda\in[-0.10,0.10]$, $a_{\rm rad}$ stays negative throughout (it equals $-2/3$ at $\lambda=0$ and varies only mildly with $\kappa\lambda$), so the distant-observer limit is always defined,
\begin{equation}
R_{\rm sh}=\frac{r_{\rm ph}}{\sqrt{1-\dfrac{2M}{r_{\rm ph}}+\dfrac{Q^2}{r_{\rm ph}^2}-K\,r_{\rm ph}^{a_{\rm rad}}}}\,,
\end{equation}
the charged, Rastall-dressed reduction of Eq.~\eqref{eq:shadow_general} in the distant-observer limit.

\noindent\textbf{Case III: $w_2=-1/2$ (Dark-energy-like).} Here $a_{\rm DE}=(1+2\kappa\lambda)/(1-\kappa\lambda)$ is positive throughout the standard window $\kappa\lambda\in[-0.10,0.10]$ (it equals $1$ at $\lambda=0$, and would only turn negative for $\kappa\lambda<-1/2$, well outside this range), so that
\begin{equation}
R_{\rm sh}\big|_{r_O\to\infty}=\text{undefined},
\end{equation}
consistent with the absence, over part of this range, of a static exterior region extending to infinity (Sec.~\ref{sec:curvature}, Fig.~\ref{fig:DE_merger}). A shadow remains well defined for any finite observer distance $r_O$ through Eq.~\eqref{eq:shadow_general}, provided $f(r_O)>0$.

\begin{figure}[htbp]
\begin{center}
\includegraphics[scale=0.43]{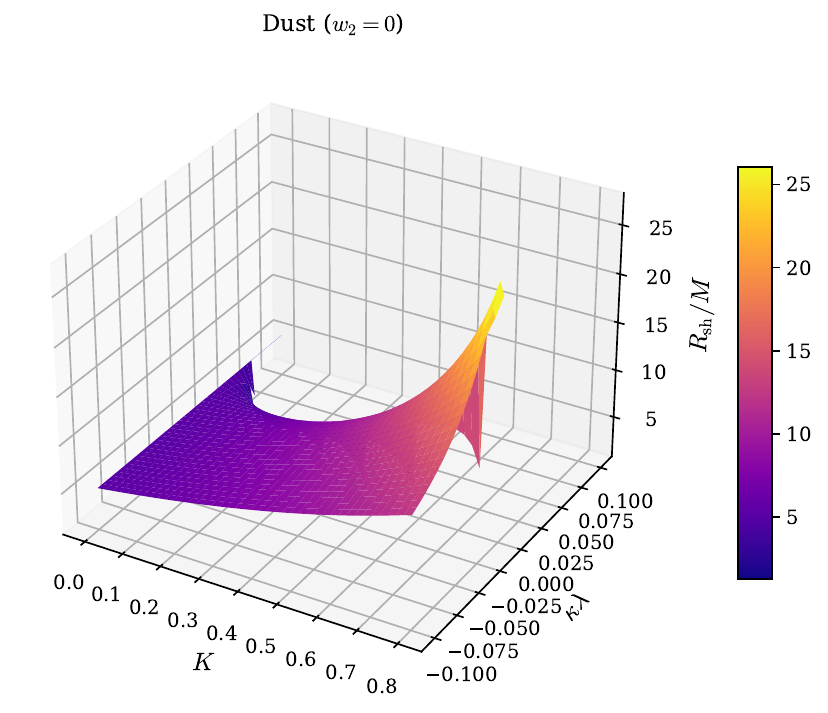}
\includegraphics[scale=0.43]{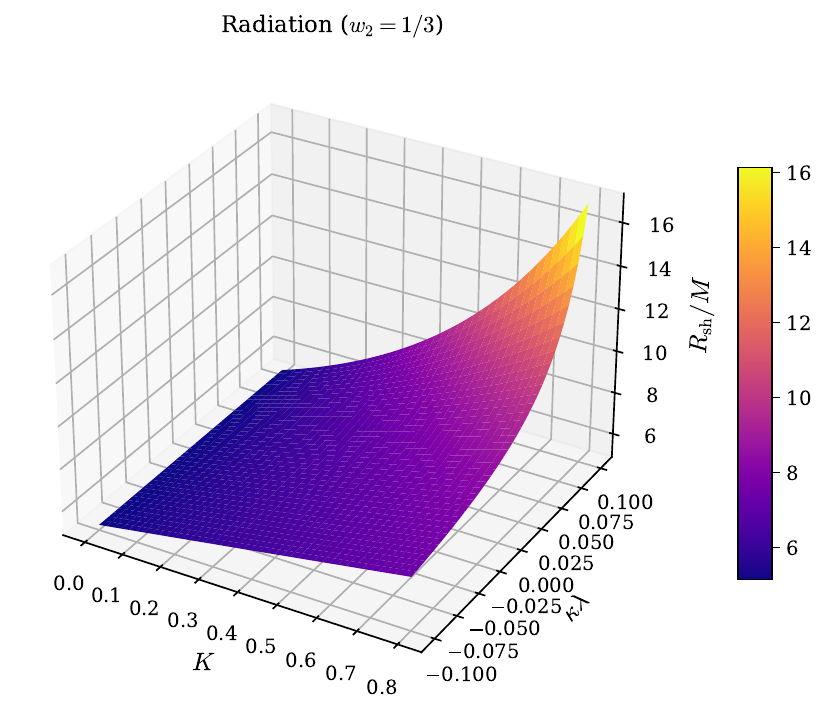}
\end{center}
\caption{\footnotesize Shadow radius $R_{\rm sh}$ as a function of $K$ and $\kappa\lambda$, for $M=1$ and $Q=0.3$, for dust (left) and radiation (right). Radiation ($a_{\rm rad}<0$ throughout the standard window $\kappa\lambda\in[-0.10,0.10]$) admits a well-defined distant-observer limit everywhere shown; dust does so only for $\kappa\lambda\le0$ ($a_{\rm dust}\le0$), the surface being left blank for $\kappa\lambda>0$ where no asymptotically flat exterior exists at $K>0$. $R_{\rm sh}$ increases with both $K$ and $|\kappa\lambda|$.}
\label{fig:shadow_lambda}
\end{figure}

Figure~\ref{fig:shadow_lambda} displays the resulting shadow radius for the dust and radiation sectors. These will be confronted directly with EHT shadow measurements of Sgr~A* and M87* in Sec.~\ref{sec:analysis}.

\section{Weak Deflection Angle}\label{sec:weak_deflection}

Gravitational lensing in the weak-field regime provides an observationally accessible, and largely geometric, complement to the near-horizon diagnostics of Sec.~\ref{sec:null_geodesics}. Among the available techniques, the method of Gibbons and Werner recasts the bending of light as a global, partly topological property of the optical metric, obtained by applying the Gauss--Bonnet theorem to the two-dimensional Riemannian geometry traced out by null rays \cite{gibbons_applications_2008,werner_gravitational_2012}. Ishihara et al.\ subsequently extended this construction to a finite-distance source and observer, dispensing with the assumption of asymptotic flatness \cite{Ishihara2016,Ishihara2017} -- precisely the generalization required here, since the metric function \eqref{eq:f_final} is asymptotically flat only for $a(\lambda,w_2)<0$ (Sec.~\ref{sec:curvature}). The electromagnetic sector contributes an additional Reissner--Nordstr\"om-type term to the optical curvature (Sec.~\ref{sec:field_eqs}), which must be propagated consistently through the Gauss--Bonnet integral alongside the Rastall-dressed Schwarzschild and Cho--Kim fluid contributions.

\subsection{Optical metric and Gaussian curvature}

For null geodesics ($ds^2=0$) confined to the equatorial plane, the metric \eqref{eq:metric} defines the optical metric $dt^2=\bar g_{ij}dx^idx^j$, i.e.\
\begin{equation}
d\sigma^2=\frac{dr^2}{f(r)^2}+\frac{r^2}{f(r)}\,d\phi^2,
\label{eq:dsigma_WD}
\end{equation}
whose Gaussian curvature, for a general metric function $f(r)$, is given by the standard Gauss--Bonnet-lensing formula \cite{gibbons_applications_2008,Ishihara2016,Ishihara2017}
\begin{equation}
\mathcal K(r)=-\frac{f(r)\sqrt{f(r)}}{r}\,\frac{d}{dr}\left[f(r)\,\frac{d}{dr}\left(\frac{r}{\sqrt{f(r)}}\right)\right].
\label{eq:K_WD}
\end{equation}
Substituting the closed-form metric function \eqref{eq:f_final}, $f(r)=1-2M/r+Q^2/r^2-Kr^{a}$ with $a\equiv a(\lambda,w_2)$, and linearizing consistently in $M$, $Q^2$, and $K$ -- discarding $\mathcal O(M^2,Q^4,K^2,MK,MQ^2,KQ^2)$, just as in the curvature-invariant expansion of Sec.~\ref{sec:curvature} -- gives
\begin{equation}
\mathcal K(r)=-\frac{2M}{r^3}+\frac{3Q^2}{r^4}-\frac{K}{2}\,a(a-1)\,r^{a-2}+\mathcal O(M^2,Q^4,K^2,MK,MQ^2,KQ^2).
\label{eq:K_expansion_WD}
\end{equation}
The first term is the familiar Schwarzschild contribution; the second is the Reissner--Nordstr\"om charge term; the third is the Rastall-dressed Cho--Kim fluid term, carrying no $1/(1-\ell)$-type normalization, since the present metric function has no overall non-asymptotic-flatness prefactor: $f(r)\to1$ identically as $M,Q,K\to0$ (this expansion was cross-checked symbolically).

\subsection{Finite-distance Gauss--Bonnet construction}

Following \cite{Ishihara2016,Ishihara2017}, consider the quadrilateral domain $\mathcal D$ bounded by the photon trajectory $\gamma$ (along which the geodesic curvature of the optical metric vanishes, $\kappa_g=0$), a radial geodesic from the observer $O$ at $r_O$, a radial geodesic from the source $S$ at $r_S$, and an auxiliary arc that is eventually removed from the construction. The Gauss--Bonnet theorem then yields the finite-distance deflection angle
\begin{equation}
\hat\alpha=-\iint_{\mathcal D}\mathcal K\,d\mathcal S+\Psi_O+\Psi_S-\pi,
\label{eq:alpha_GB_WD}
\end{equation}
where $\Psi_O$ and $\Psi_S$ are the angles between the photon trajectory and the local radial direction at $O$ and $S$, respectively, and the optical-metric surface element is $d\mathcal S=r\,f(r)^{-3/2}\,dr\,d\phi$. The impact parameter $b\equiv \mathrm L/\mathrm E$, defined at the point of closest approach $r_0$ through
\begin{equation}
b^2=\frac{r_0^2}{f(r_0)},
\label{eq:b_WD}
\end{equation}
remains well defined without any assumption of asymptotic flatness. To leading order the trajectory is approximated by the straight line $r(\phi)\simeq b/\sin\phi$, and the local angles satisfy the exact relations
\begin{equation}
\sin\Psi_O=\frac{b\sqrt{f(r_O)}}{r_O},\qquad \sin\Psi_S=\frac{b\sqrt{f(r_S)}}{r_S}.
\label{eq:PsiOS_WD}
\end{equation}
Because $\mathcal K$ in Eq.~\eqref{eq:K_expansion_WD} is already linear in $(M,Q^2,K)$, the surface element and trajectory may be evaluated at their flat-space (zeroth-order) values in the curvature integral, $d\mathcal S\simeq r\,dr\,d\phi$ and $r(\phi)\simeq b/\sin\phi$, without affecting the order of approximation retained. At this order the three contributions in Eq.~\eqref{eq:K_expansion_WD} add linearly,
\begin{equation}
\hat\alpha=\hat\alpha_M+\hat\alpha_Q+\hat\alpha_K+\mathcal O(M^2,Q^4,K^2,MK,MQ^2,KQ^2).
\label{eq:alpha_total_WD}
\end{equation}

\subsection{Mass and charge contributions}

Carrying out the Gauss--Bonnet integral \eqref{eq:alpha_GB_WD} term by term for the $-2M/r^3$ and $+3Q^2/r^4$ pieces of Eq.~\eqref{eq:K_expansion_WD} gives the closed forms
\begin{align}
\hat\alpha_M&=\frac{2M}{b}\left(\sqrt{1-\frac{b^2}{r_O^2}}+\sqrt{1-\frac{b^2}{r_S^2}}\right),
\label{eq:alpha_M_WD}\\[4pt]
\hat\alpha_Q&=\frac{3Q^2}{4b^2}\left[\arcsin\frac{b}{r_O}+\arcsin\frac{b}{r_S}-\pi-\frac{b}{r_O}\sqrt{1-\frac{b^2}{r_O^2}}-\frac{b}{r_S}\sqrt{1-\frac{b^2}{r_S^2}}\right],
\label{eq:alpha_Q_WD}
\end{align}
each depending on $(\lambda,w_2)$ only implicitly, through $f(r_0)$ in the definition \eqref{eq:b_WD} of $b$, and both have been cross-checked by direct evaluation of the Gauss--Bonnet integral \eqref{eq:alpha_GB_WD} against the linearized curvature \eqref{eq:K_expansion_WD}.

Equation~\eqref{eq:alpha_M_WD} is the direct charged-Rastall counterpart of the finite-distance Schwarzschild formula of \cite{Ishihara2016}; it carries no $\lambda$-dependent rescaling, since the mass and charge sectors are Rastall-neutral (Sec.~\ref{sec:field_eqs}), and all of the $\lambda$-dependence of $\hat\alpha$ resides in $\hat\alpha_K$ below. In the distant-source, distant-observer limit $r_O,r_S\to\infty$,
\begin{equation}
\hat\alpha_M\to\frac{4M}{b},\qquad \hat\alpha_Q\to-\frac{3\pi Q^2}{4b^2},
\label{eq:alpha_MQ_asymptotic}
\end{equation}
reproducing exactly the textbook Reissner--Nordstr\"om weak-deflection result; the charge term is sign-definite and always reduces the net bending relative to Schwarzschild, for either sign of $Q$.

\subsection{Fluid contribution}

The fluid piece of Eq.~\eqref{eq:K_expansion_WD} is handled by the same finite-distance construction, following the master integral
\begin{equation}
\hat\alpha_K=\frac{K(1-a)}{2}\left\{\int_0^{\phi_0}\left[\left(\frac{b}{\sin\phi}\right)^{a}-r_O^{a}\right]d\phi+\int_{\phi_0}^{\pi}\left[\left(\frac{b}{\sin\phi}\right)^{a}-r_S^{a}\right]d\phi\right\},
\label{eq:alpha_K_master_WD}
\end{equation}
with $\phi_0$ the azimuthal angle at the point of closest approach; as in the finite-distance construction of \cite{Ishihara2016,Ishihara2017}, no accompanying $f_0$ factor appears here. Equation~\eqref{eq:alpha_K_master_WD}, as typeset, is only the curvature-surface-integral piece of the finite-distance Gauss--Bonnet relation \eqref{eq:alpha_GB_WD}; on its own it is not yet equal to $\hat\alpha_K$. This is immediately visible at $a=0$: there $(b/\sin\phi)^0-r_O^0=(b/\sin\phi)^0-r_S^0\equiv0$ identically, so Eq.~\eqref{eq:alpha_K_master_WD} vanishes for any choice of $\phi_0$, $r_O$, and $r_S$ -- including with the finite-distance values $\phi_O\to\phi_0\to\pi-\phi_S$ substituted for the bounds -- whereas the true deflection angle at $a=0$ does not (it reduces instead to the exact, $b$-independent value given below in Eq.~\eqref{eq:alpha_K_a0_exact}). The missing contribution is the linear-in-$K$ part of the boundary term $\Psi_O+\Psi_S$ of Eq.~\eqref{eq:alpha_GB_WD}, which a pure curvature-surface integral cannot supply under any choice of integration bounds. In the closed form derived next, this boundary contribution is restored by evaluating the two endpoint terms at the genuine finite-distance angles $\phi_O\equiv\arcsin(b/r_O)$ and $\phi_S\equiv\arcsin(b/r_S)$ rather than at the shared leading-order value $\phi_0\to\pi/2$; it is this step, and not Eq.~\eqref{eq:alpha_K_master_WD} alone, that allows Eq.~\eqref{eq:alpha_K_WD} below to reproduce the exact $a=0$ result. In the weak-field regime ($r_O,r_S\gg b$, i.e.\ $\phi_0\to\pi/2$ at leading order), the angular integral is dominated by the Euler Beta-function identity
\begin{equation}
\int_0^{\pi}\sin^{-a}\phi\,d\phi=\sqrt\pi\,\frac{\Gamma\!\left(\frac{1-a}{2}\right)}{\Gamma\!\left(\frac{2-a}{2}\right)},\qquad a<1,
\label{eq:I_a_WD}
\end{equation}
so that Eq.~\eqref{eq:alpha_K_master_WD} evaluates to
\begin{equation}
\hat\alpha_K\simeq\frac{K(1-a)}{2}\left[\,b^{a}\sqrt\pi\,\frac{\Gamma\!\left(\frac{1-a}{2}\right)}{\Gamma\!\left(\frac{2-a}{2}\right)}-\phi_O\,r_O^{a}-\phi_S\,r_S^{a}\,\right],\qquad a<1,
\label{eq:alpha_K_WD}
\end{equation}
with $\phi_O\equiv\arcsin(b/r_O)$ and $\phi_S\equiv\arcsin(b/r_S)$ the same finite-distance angles used above, and reducing, as $r_O,r_S\to\infty$, to
\begin{equation}
\hat\alpha_K\to\frac{K(1-a)}{2}\,b^{a}\sqrt\pi\,\frac{\Gamma\!\left(\frac{1-a}{2}\right)}{\Gamma\!\left(\frac{2-a}{2}\right)}.
\label{eq:alpha_K_asymptotic_WD}
\end{equation}
Equation~\eqref{eq:alpha_K_WD} requires $a<1$ for the underlying angular integral \eqref{eq:I_a_WD} to converge, and this convergence is only formal: because $\Gamma\!\left(\frac{1-a}{2}\right)$ develops a pole as $a\to1^-$, the closed form loses quantitative accuracy well before that limit is reached. We have checked Eq.~\eqref{eq:alpha_K_WD} against a fully independent, first-principles calculation: direct integration of the exact null-geodesic orbit equation, with $\hat\alpha$ read off via Eq.~\eqref{eq:alpha_GB_WD} using the exact $\Psi_O,\Psi_S$. This method reproduces Eqs.~\eqref{eq:alpha_M_WD}--\eqref{eq:alpha_Q_WD} and the $a=0$ result \eqref{eq:alpha_K_a0_exact} to 5--6 significant figures, confirming both the method itself and Eq.~\eqref{eq:alpha_K_WD} near $a=0$. Away from $a=0$, however, the same check shows that Eq.~\eqref{eq:alpha_K_WD} overestimates the true $\hat\alpha_K$ by a factor of order $\sim1.6$ at $a=0.7$, $\sim4$ at $a=0.9$, and $\sim40$ at $a=0.99$, at representative finite-distance parameters; this persists even at $r_O=r_S=10^5M$ and is therefore not a finite-distance artifact. For this reason, sectors or parameter ranges in which $a$ approaches or exceeds unity are treated throughout this work by direct numerical integration of the exact null-geodesic orbit equation -- rather than of Eq.~\eqref{eq:alpha_K_master_WD}, which omits the boundary-term contribution and so cannot be relied on either --much as the horizon and photon-sphere equations already required numerical root-finding wherever $a$ is non-integer (Secs.~\ref{sec:curvature} and \ref{sec:null_geodesics}).

The behaviour of Eq.~\eqref{eq:alpha_K_WD} at $a=0$ requires some care. The vanishing of the prefactor $a(a-1)$ in the local Gaussian curvature of Eq.~\eqref{eq:K_expansion_WD} at $a=0$ might suggest that the fluid drops out of the weak deflection angle altogether, $\hat\alpha_K|_{a=0}=0$, for any $K$. This conclusion does not follow, for the following reason. It is true that $a=0$ reduces the fluid term in $f(r)$ to a pure additive constant, $-Kr^{0}=-K$, so that the local curvature $\mathcal K_K\propto a(a-1)\,r^{a-2}$ sourced by the fluid vanishes pointwise: at $a=0$ the fluid contributes no local curvature to the optical metric. But the finite-distance Gauss--Bonnet theorem, Eq.~\eqref{eq:alpha_GB_WD}, equates $\hat\alpha$ to the curvature integral together with the boundary angles $\Psi_O+\Psi_S-\pi$, and the latter do not collapse to their flat-space value once $f(r\to\infty)\neq1$ -- precisely the situation at $a=0$, where $f(r_O)\to1-K$ rather than $1$ (Sec.~\ref{sec:null_geodesics}, below Eq.~\eqref{eq:shadow_general}). The $a=0$ spacetime is therefore not asymptotically flat in the strict sense: it carries a permanent, $K$-dependent solid-angle deficit, and the finite-distance construction retains a residual global contribution to $\hat\alpha_K$ even as $r_O,r_S\to\infty$, on top of the (here vanishing) local-curvature piece.

This is already visible without any additional calculation, simply by evaluating the manuscript's own closed-form asymptotic limit, Eq.~\eqref{eq:alpha_K_asymptotic_WD}, at $a=0$: with $\Gamma(1/2)=\sqrt\pi$ and $\Gamma(1)=1$,
\begin{equation}
\hat\alpha_K\big|_{a=0}=\frac{K}{2}\,\sqrt\pi\,\frac{\Gamma(1/2)}{\Gamma(1)}=\frac{\pi K}{2}\neq0,
\label{eq:alpha_K_a0}
\end{equation}
in direct tension with a naive reading of the vanishing curvature prefactor. A fully independent check of Eq.~\eqref{eq:alpha_K_a0}, non-perturbative in $K$, comes from setting $M=Q=0$ and $a=0$ directly in Eq.~\eqref{eq:f_final}: the metric function collapses to the exactly solvable constant $f(r)=1-K\equiv C$, for which the null-geodesic equation $u''+Cu=0$ ($u\equiv1/r$) integrates to $u(\phi)=\sin(\sqrt C\,\phi)/(b\sqrt C)$, giving the exact, $b$-independent deflection
\begin{equation}
\hat\alpha\big|_{a=0}=\pi\left(\frac{1}{\sqrt{1-K}}-1\right)=\frac{\pi K}{2}+\mathcal O(K^2),
\label{eq:alpha_K_a0_exact}
\end{equation}
which reproduces Eq.~\eqref{eq:alpha_K_a0} exactly at the order linear in $K$ retained throughout this section. Equation~\eqref{eq:alpha_K_a0_exact} is the standard solid-angle-deficit (global-monopole-type) deflection associated with any metric for which $f(r\to\infty)\to C\neq1$, familiar from the Barriola--Vilenkin monopole and independent of the impact parameter $b$.

The resolution of the apparent paradox is therefore that $a(a-1)\to0$ kills only the local curvature contribution to $\hat\alpha_K$ at $a=0$, not the global, boundary-angle contribution carried by $\Psi_O,\Psi_S$ in Eq.~\eqref{eq:alpha_GB_WD}; the two coincide only when the spacetime is asymptotically flat, i.e.\ for $a<0$, which $a=0$ marginally fails to be. Here, $a=0$ is precisely the dust-sector value $a_{\rm dust}=4\kappa\lambda/(1-2\kappa\lambda)$ at the strict general-relativistic point $\lambda=0$ (Secs.~\ref{sec:curvature} and~\ref{sec:null_geodesics}). But -- correcting the conclusion one would otherwise be tempted to draw from this coincidence -- the dust-sector weak deflection angle does not vanish at $\lambda=0$: by Eq.~\eqref{eq:alpha_K_a0}, $\hat\alpha_K^{\rm dust}$ instead reduces, at $\lambda=0$, to the universal deficit value $\pi K/2$, independent of $b$, $r_O$, and $r_S$, and it is the fluid amplitude $K$ alone -- not $\lambda$ -- that controls whether this term vanishes. For $\lambda\neq0$ ($a_{\rm dust}\neq0$), the full expression \eqref{eq:alpha_K_WD} applies, and the fluid contribution instead follows the ordinary $b$-dependent falloff $\propto b^{a_{\rm dust}}$, finite-distance for $a_{\rm dust}>0$ and asymptotically-flat for $a_{\rm dust}<0$.

\subsection{The three equation-of-state sectors}

Inserting the sector-specific exponents of Eq.~\eqref{eq:a_sectors} into Eq.~\eqref{eq:alpha_K_WD} gives the fluid contribution to $\hat\alpha$ for each sector. Since none of the three sectors in Eq.~\eqref{eq:a_sectors} reduces identically to a fixed value of $a$ for arbitrary $\lambda$, all three are formally governed by the same general formula \eqref{eq:alpha_K_WD}, with no separate dust-specific derivation required; its quantitative reliability, however, differs sharply across sectors and across the parameter range, as the caveat below makes precise.

\begin{figure}[htbp]
\centering
\includegraphics[width=\textwidth]{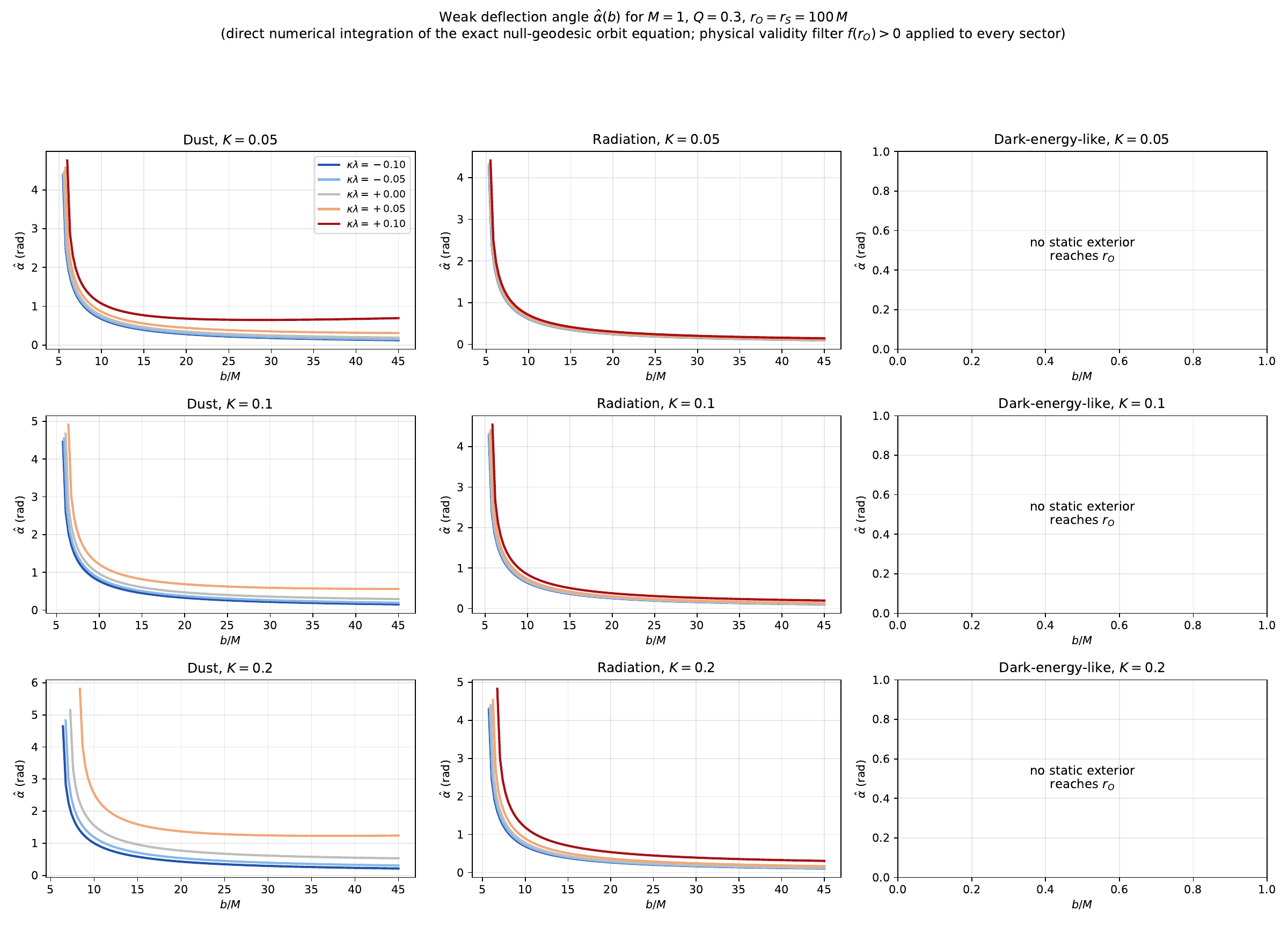}
\caption{\footnotesize The weak deflection angle $\hat\alpha(b)$, for $M=1$, $Q=0.3$,
$K=0.1$, $r_O=r_S=100\,M$, and several values of $\kappa\lambda\in[-0.10,0.10]$, for the
dust, radiation, and dark-energy-like sectors, obtained throughout by direct numerical
integration of the exact null-geodesic orbit equation rather than from the linearized
closed forms Eqs.~\eqref{eq:alpha_total_WD}--\eqref{eq:alpha_K_WD}. No curve is shown for
the dark-energy-like sector, at any $\kappa\lambda$ in this window, nor for the dust
sector at $\kappa\lambda=+0.10$: in both cases $f(r_O)<0$, so no static exterior reaches
the chosen observer position $r_O=100\,M$ (cf.\ Sec.~\ref{sec:curvature} and
Fig.~\ref{fig:DE_merger}), and $\hat\alpha$ is simply undefined there.}
\label{fig:weak_deflection}
\end{figure}

One parameter range requires a caveat. Within the admissible window
$\kappa\lambda\in[-0.10,0.10]$ used throughout this work, $a_{\rm dust}$ and $a_{\rm rad}$
remain below unity ($a_{\rm dust}\in[-0.33,0.50]$, $a_{\rm rad}\in[-0.95,-0.18]$), but
Eq.~\eqref{eq:alpha_K_WD} is quantitatively unreliable near $a\simeq0.5$ (a
non-negligible, $\sim20\%$ error) and, more fundamentally, cannot by itself signal when
the chosen observer position falls outside the static region altogether. For this
reason every curve shown in Fig.~\ref{fig:weak_deflection} -- dust and radiation
included, not only the dark-energy-like sector -- is obtained by direct numerical
integration of the exact null-geodesic orbit equation, with the validity condition
$f(r_O)>0$ enforced uniformly across all three sectors.

For the same reason as the distant-observer shadow in Sec.~\ref{sec:null_geodesics} ($f(r_O)<0$ at $r_O=100\,M$, $K=0.1$; Fig.~\ref{fig:DE_merger}), the dark-energy-like sector is excluded from Fig.~\ref{fig:weak_deflection}; the same condition also excludes the dust curve at $\kappa\lambda=+0.10$, and further dust/radiation curves at larger $K$ (cf.\ the extended, multi-$K$ version of this figure).

\paragraph*{Limiting cases.} Equation~\eqref{eq:alpha_total_WD}, together with Eqs.~\eqref{eq:alpha_M_WD}--\eqref{eq:alpha_K_WD}, reduces correctly in every relevant limit: to the Rastall-independent Reissner--Nordstr\"om angle $\hat\alpha_M+\hat\alpha_Q$ as $K\to0$, to the uncharged Rastall--Cho--Kim angle $\hat\alpha_M+\hat\alpha_K$ as $Q\to0$, to the General-Relativistic, uncharged Cho--Kim result of Bad\'{\i}a and Eiroa \cite{badia2023shadow} as $\lambda,Q\to0$, and to the standard Schwarzschild value $\hat\alpha\to4M/b$ as $K,Q\to0$ -- the same set of limits checked for the curvature invariants in Sec.~\ref{sec:field_eqs}.

As illustrated schematically in Fig.~\ref{fig:weak_deflection}, $\hat\alpha(b)$ decreases monotonically with the impact parameter in every sector, as for ordinary Schwarzschild and Reissner--Nordstr\"om lensing, with the charge $Q$ always acting to suppress the bending [Eq.~\eqref{eq:alpha_MQ_asymptotic}] and the fluid amplitude $K$ enhancing the bending for $K>0$ and suppressing it for $K<0$ in every sector: the prefactor $(1-a)$ and the Gamma-function ratio in Eq.~\eqref{eq:alpha_K_asymptotic_WD} are both positive throughout the admissible range $a<1$, so the sign of $\hat\alpha_K$ tracks the sign of $K$ alone - including at the marginal dust value $a=0$, where $\hat\alpha_K\to\pi K/2$ rather than vanishing [Eq.~\eqref{eq:alpha_K_a0}]. Because $a_{\rm dust}$ and $a_{\rm rad}$ remain small in magnitude over the admissible range of $\kappa\lambda$, the dust and radiation sectors show only a mild $\lambda$-sensitivity in $\hat\alpha(b)$; the dark-energy-like sector, by contrast, exhibits the strongest parametric sensitivity, consistently with its already-identified tendency to depart furthest from the Reissner--Nordstr\"om baseline in the horizon, photon-sphere, and shadow analyses of Secs.~\ref{sec:curvature}--\ref{sec:null_geodesics}. These weak-lensing observables provide an additional, independent handle on the triplet $(\lambda,Q,K)$, to be confronted in Sec.~\ref{sec:analysis} with the strong-deflection regime and with Event Horizon Telescope shadow measurements of Sgr~A* and M87*.

\section{Gravitational lensing in SDL}\label{sec:strong_lensing}

In this section we turn to the strong-deflection limit (SDL) of gravitational lensing by the charged, Rastall-dressed, Cho--Kim black hole of Sec.~\ref{sec:field_eqs}, with metric function $f(r)$ given in Eq.~\eqref{eq:f_final}. This complements the weak-field Gauss--Bonnet analysis of Sec.~\ref{sec:weak_deflection} and the photon-sphere and shadow analysis of Sec.~\ref{sec:null_geodesics}. In the SDL, the closest-approach distance $r_0$ approaches the photon-sphere radius $r_{\rm ph}$ defined by Eq.~\eqref{eq:photonsphere_general}, and the deflection angle grows without bound, exceeding $2\pi$ for a photon that completes one or more loops around the black hole, and diverging logarithmically as $r_0\to r_{\rm ph}$ \cite{Bozza:2002zj}.

\subsection{Deflection angle near the photon sphere}

For a photon confined to the equatorial plane of the metric \eqref{eq:metric}, the conserved quantities of Eq.~\eqref{eq:geo_conserved} together with the null condition $ds^2=0$ give the orbit equation
\begin{equation}
\left(\frac{dr}{d\phi}\right)^2=\frac{r^4}{b^2}-r^2f(r),
\label{eq:orbit_SDL}
\end{equation}
with impact parameter $b\equiv\mathrm L/\mathrm E$. The turning point $r_0$, defined by $dr/d\phi=0$, reproduces exactly the relation already used in the weak-deflection analysis [Eq.~\eqref{eq:b_WD}],
\begin{equation}
b^2=\frac{r_0^2}{f(r_0)},
\label{eq:b0_SDL}
\end{equation}
so that the impact parameter is defined identically in the weak- and strong-field regimes; only the proximity of $r_0$ to $r_{\rm ph}$ distinguishes the two. Integrating Eq.~\eqref{eq:orbit_SDL}, the total azimuthal angle swept by the photon from closest approach to infinity is
\begin{equation}
I(r_0)=2\int_{r_0}^{\infty}\frac{dr}{r\sqrt{\dfrac{r^2}{b^2}-f(r)}},
\label{eq:I_r0_SDL}
\end{equation}
and the deflection angle follows as
\begin{equation}
\alpha_D(r_0)=I(r_0)-\pi.
\label{eq:alpha_D_SDL}
\end{equation}
The integrand of Eq.~\eqref{eq:I_r0_SDL} develops an increasingly sharp peak as $r_0\to r_{\rm ph}$, because $f(r)/r^2$ attains its maximum precisely at $r=r_{\rm ph}$ -- the same condition $2f(r_{\rm ph})=r_{\rm ph}f'(r_{\rm ph})$ underlying the photon-sphere equation \eqref{eq:photonsphere_general}. Following Bozza \cite{Bozza:2002zj} and its extensions to finite-distance and alternative spacetimes \cite{Virbhadra:1999nm,Islam:2022ybr,Vachher:2024ezs}, Eq.~\eqref{eq:I_r0_SDL} is expanded in the variable $z=1-r_0/r$ about $z=0$; separating the resulting integral into a divergent and a regular piece yields the standard logarithmic form
\begin{equation}
\alpha_D(b)=\bar a\,\log\!\left(\frac{b}{b_c}-1\right)+\bar b+\mathcal O(b-b_c),
\label{eq:alpha_SDL_log}
\end{equation}
where $\bar a$ and $\bar b$ are the strong-lensing coefficients, determined entirely by $f(r)$ and its first two derivatives at $r=r_{\rm ph}$ through the general formulas of \cite{Bozza:2002zj,Kumar:2020sag,islam2020gravitational}, here specialized to the sector-dependent exponent $a(\lambda,w_2)$ of Eq.~\eqref{eq:exponent_a} and to a nonzero charge $Q$. The quantity
\begin{equation}
b_c\equiv\lim_{r_0\to r_{\rm ph}}b(r_0)=\frac{r_{\rm ph}}{\sqrt{f(r_{\rm ph})}}
\label{eq:bc_def_SDL}
\end{equation}
is the critical impact parameter, and it is precisely the quantity that enters the distant-observer shadow radius of Sec.~\ref{sec:null_geodesics}: $b_c=R_{\rm sh}\big|_{r_O\to\infty}$ [Eq.~\eqref{eq:shadow_general}], wherever that limit exists.

Limiting cases. Eqs.~\eqref{eq:alpha_SDL_log}--\eqref{eq:bc_def_SDL} reduce, as they must, to the Reissner--Nordstr\"om strong-deflection limit at $K=0$ (with $r_{\rm ph}$, $b_c$ given by Eq.~\eqref{eq:r0_photon}) and further to the Schwarzschild values $r_{\rm ph}=3M$, $b_c=3\sqrt3\,M$, $|\bar a|=1$ at $Q=0$, $\lambda\to0$ -- the celebrated Bozza coefficient \cite{Bozza:2002zj}, checked directly by numerically integrating Eq.~\eqref{eq:I_r0_SDL} for $r_0\to3M^+$ -- here $\bar a=-1$ in the sign convention of Eq.~\eqref{eq:alpha_SDL_log} (equivalently $\bar a=+1$ in the complementary convention $\alpha=-\bar a\log(\cdot)+\bar b$ used in \cite{Bozza:2002zj}). To keep Eqs.~\eqref{eq:sep_SDL} and \eqref{eq:rmag_SDL} well-defined with $s,r_{\rm mag}>0$, both of these -- and every numerical value of $\bar a$ quoted below, including in Sec.~\ref{sec:analysis} -- are reported in this latter, positive-Bozza-coefficient convention ($\bar a=+1$ for Schwarzschild) rather than in the literal sign of Eq.~\eqref{eq:alpha_SDL_log}.

\subsection{The critical impact parameter across the three equation-of-state sectors}

Because $b_c$ in Eq.~\eqref{eq:bc_def_SDL} coincides with the $r_O\to\infty$ limit of the shadow radius already analyzed in Sec.~\ref{sec:null_geodesics}, the existence of a genuine, distant-observer SDL is controlled by the sign of the sector-dependent exponent $a(\lambda,w_2)$, in the same way as for $R_{\rm sh}$: as established there (Fig.~\ref{fig:shadow_lambda}), a well-defined $b_c$ exists for dust only when $\kappa\lambda<0$, for radiation throughout the admissible window $\kappa\lambda\in[-0.10,0.10]$, and never for the dark-energy-like sector.

\noindent\textbf{Dust ($w_2=0$).} For $\kappa\lambda<0$, $b_c=r_{\rm ph}/\sqrt{f(r_{\rm ph})}$ together with Eq.~\eqref{eq:alpha_SDL_log} furnish a standard SDL. At $\lambda=0$ exactly ($a_{\rm dust}=0$), $f(r\to\infty)\to1-K$ rather than $1$: the spacetime carries the permanent, $K$-dependent solid-angle deficit already identified in Sec.~\ref{sec:weak_deflection} [Eq.~\eqref{eq:alpha_K_a0_exact}], so that $b_c$ remains finite but the relation between $\theta_\infty$ and $b_c$ below is correspondingly rescaled by $\sqrt{1-K}$. For $\kappa\lambda>0$, no asymptotically flat exterior reaches the observer (Sec.~\ref{sec:null_geodesics}), $b_c$ in the strict sense of Eq.~\eqref{eq:bc_def_SDL} does not exist, and a finite-distance generalization of the construction above -- along the lines of \cite{Ishihara2016,Ishihara2017} already used for $\hat\alpha$ in Sec.~\ref{sec:weak_deflection} -- would be required instead.

\noindent\textbf{Radiation ($w_2=1/3$).} $b_c$ and the SDL of Eq.~\eqref{eq:alpha_SDL_log} are well defined throughout the admissible window.

\noindent\textbf{Dark-energy-like ($w_2=-1/2$).} Since $R_{\rm sh}\big|_{r_O\to\infty}$, and hence $b_c$ itself, are undefined (Sec.~\ref{sec:null_geodesics}), no genuine distant-observer SDL exists in this sector, though a finite-distance strong-lensing analysis analogous to Eq.~\eqref{eq:shadow_general} remains possible in principle, falling outside the asymptotic Bozza construction used here.

\begin{figure}[htbp]
\begin{center}
\includegraphics[scale=0.45]{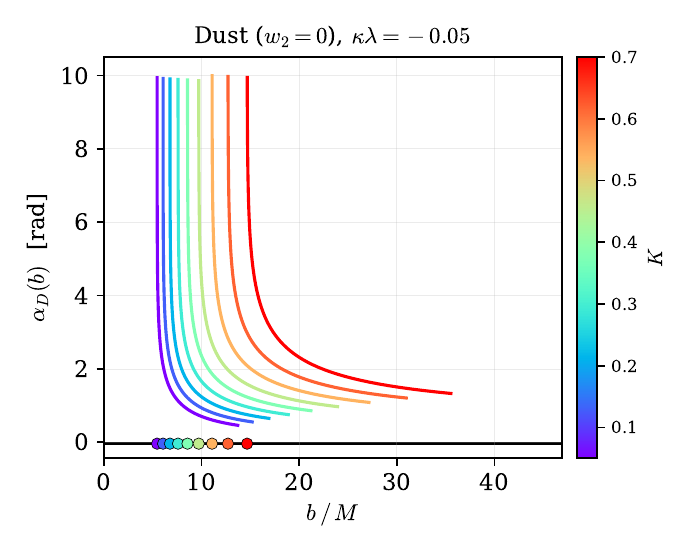}
\includegraphics[scale=0.45]{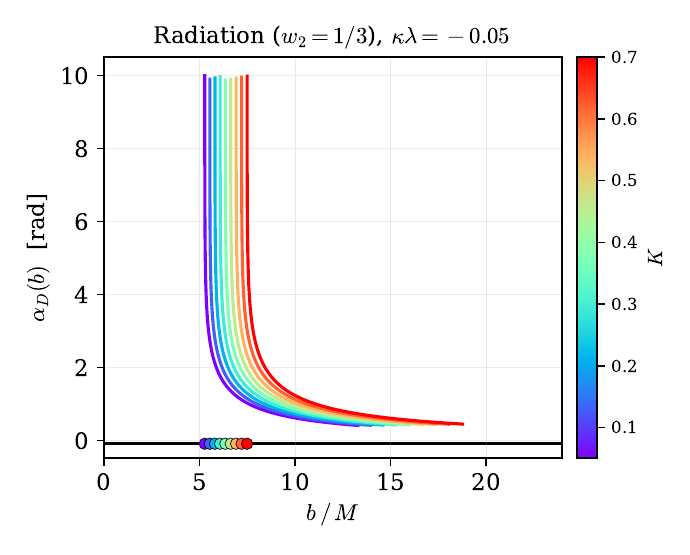}\\
\includegraphics[scale=0.45]{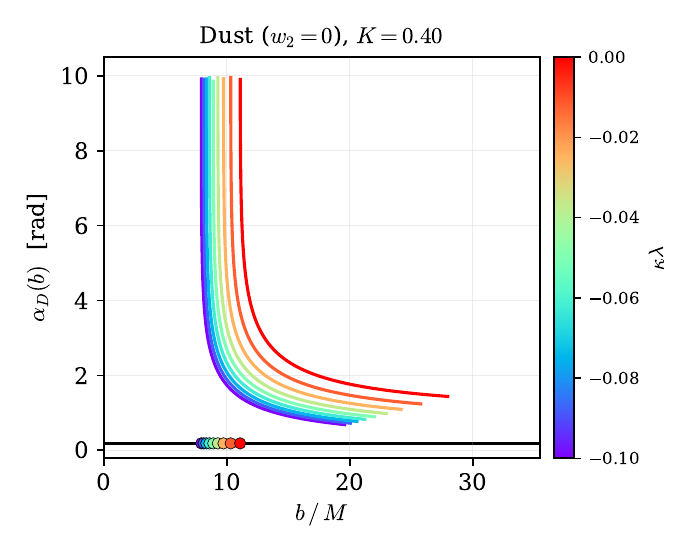}
\includegraphics[scale=0.45]{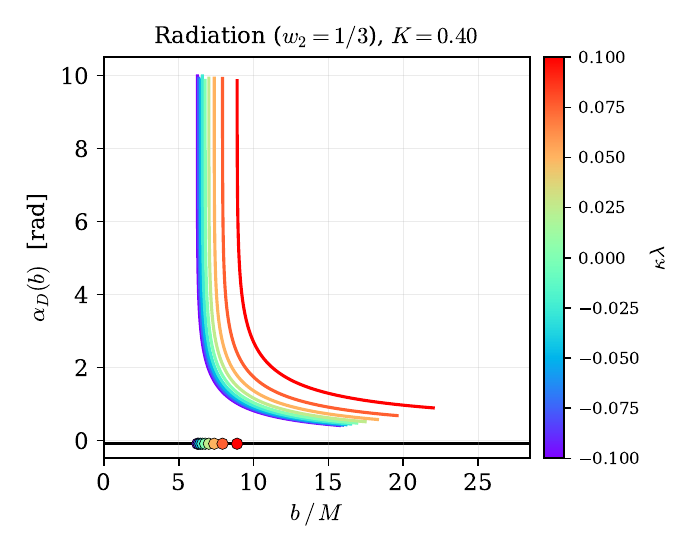}
\end{center}
\caption{\footnotesize The deflection angle $\alpha_D(b)$ in the SDL, Eq.~\eqref{eq:alpha_SDL_log}, for the dust (left column) and radiation (right column) sectors, at fixed $M=1$, $Q=0.3$. Top row: fixed $\kappa\lambda=-0.05$, varying $K\in[0.05,0.70]$. Bottom row: fixed $K=0.40$, varying $\kappa\lambda$ -- restricted to $\kappa\lambda\in[-0.10,0]$ for dust, where $a_{\rm dust}\le0$, and spanning the full admissible window $\kappa\lambda\in[-0.10,0.10]$ for radiation, where $a_{\rm rad}<0$ throughout. In every panel, the color scale tracks the varied parameter and the dots on the black solid baseline mark the critical impact parameter $b_c$ at which $\alpha_D(b)$ diverges. No panel is shown for the dark-energy-like sector, for which $b_c$ is undefined throughout the standard window.}
\label{fig:strong_deflection}
\end{figure}

Figure~\ref{fig:strong_deflection} shows $\alpha_D(b)$ for the dust and radiation sectors: in both cases the deflection angle increases monotonically and diverges as $b\to b_c^+$, with $b_c$ shifting to larger values as $|\kappa\lambda|$ and $K$ increase, consistent with the widening of the photon sphere already noted in Fig.~\ref{fig:photonsphere_lambda}.

\subsection{Lens equation and strong-lensing observables}

With the source and the observer both placed in an asymptotically flat region, far from the lens and nearly aligned with it, the lens equation takes the Virbhadra--Ellis form \cite{Virbhadra:1999nm,Bozza:2002zj,Bozza:2008ev}
\begin{equation}
\beta=\theta-\frac{D_{LS}}{D_{OL}+D_{LS}}\,\Delta\alpha_n,
\label{eq:lenseq_SDL}
\end{equation}
where $\beta$ and $\theta$ are the angular positions of the source and of the $n$-th relativistic image, measured from the optical axis, $D_{OL}$ and $D_{LS}$ are the observer--lens and lens--source distances (with $D_{OS}\approx D_{OL}+D_{LS}$), and $\Delta\alpha_n=\alpha(\theta)-2n\pi$ is the excess of the deflection angle over $n$ complete loops, with $0<\Delta\alpha_n\ll1$ throughout the SDL. Following Bozza \cite{Bozza:2002zj,kumar2026probing}, the three characteristic observables of the SDL are
\begin{align}
\theta_\infty&=\frac{b_c}{D_{OL}},\label{eq:theta_inf_SDL}\\
s&=\theta_1-\theta_\infty\approx\theta_\infty\exp\!\left(\frac{\bar b}{\bar a}-\frac{2\pi}{\bar a}\right),\label{eq:sep_SDL}\\
r_{\rm mag}&=\frac{\mu_1}{\sum_{n=2}^\infty\mu_n}\approx\frac{5\pi}{\bar a\,\log 10},\label{eq:rmag_SDL}
\end{align}
where $\theta_\infty$ is the asymptotic angular radius of the relativistic-image sequence, $s$ is the angular separation between the outermost image $\theta_1$ and $\theta_\infty$, and $r_{\rm mag}$ is the ratio of the flux of the first image to that of all higher-order images combined. By construction, $r_{\rm mag}$ does not depend on $D_{OL}$, making it a comparatively clean, purely geometric probe of the near-horizon region; $\theta_\infty$ and $s$, together with $b_c$, $\bar a$, and $\bar b$, depend on the full parameter triplet $(\lambda,Q,K)$ through $r_{\rm ph}$ and $f(r)$ in each equation-of-state sector. This is precisely what will allow Event Horizon Telescope measurements of the angular shadow size of Sgr~A* and M87* to place, at fixed charge $Q$, observational bounds on the fluid amplitude $K$.
\section{Analysis of Lensing Observables for Supermassive Black Holes}\label{sec:analysis}

In this section we apply the strong-deflection formalism of Sec.~\ref{sec:strong_lensing} to estimate the relativistic-image observables $\theta_\infty$, $s$, and $r_{\rm mag}$ for the supermassive black holes Sgr~A* and M87*, modelled as charged, Rastall-dressed, Cho--Kim anisotropic-fluid black holes, and to place, at fixed charge $Q$, EHT-based constraints on the fluid amplitude $K$ for representative values of the Rastall coupling $\kappa\lambda$. We adopt standard mass and distance determinations for both sources. For M87*, the estimated mass and distance are $M=(6.5\pm0.7)\times10^{9}M_\odot$ and $d=16.8$ Mpc \cite{Akiyama:2019mass}; for Sgr~A*, $M=4.0^{+1.1}_{-0.6}\times10^{6}M_\odot$ and $d=8.15\pm0.15$ kpc \cite{Akiyama:2022}. We have verified that no subsequent EHT Collaboration publication has revised these mass, distance, or shadow-diameter determinations, so the values used below remain current.

Because the full parameter space is now the triplet $(\kappa\lambda,Q,K)$, we hold the charge fixed at the fiducial value $Q=0.3$ already used throughout Secs.~\ref{sec:curvature}--\ref{sec:strong_lensing} (Figs.~\ref{fig:horizons}, \ref{fig:photonsphere_lambda}--\ref{fig:strong_deflection}), and tabulate $\theta_\infty$, $s$, and $r_{\rm mag}$ over a grid of $(\kappa\lambda,K)$ for the dust ($w_2=0$) and radiation ($w_2=1/3$) sectors. These are the only two sectors for which $b_c$ -- and hence a genuine, distant-observer strong-deflection limit -- is well defined throughout the admissible window $\kappa\lambda\in[-0.10,0.10]$ (Sec.~\ref{sec:null_geodesics}); the dark-energy-like sector never admits a distant-observer shadow there and is excluded from the table. Because the dust sector additionally requires $\kappa\lambda<0$ for asymptotic flatness, its grid is restricted to $\kappa\lambda\in[-0.10,0]$, while the radiation sector spans the full window $\kappa\lambda\in[-0.10,0.10]$.
For each point of the grid, $r_{\rm ph}$ is located as the (unique, outer) numerical root of Eq.~\eqref{eq:photonsphere_general} above the outer horizon, $b_c=r_{\rm ph}/\sqrt{f(r_{\rm ph})}$ follows from Eq.~\eqref{eq:bc_def_SDL}, and the strong-lensing coefficients $\bar a,\bar b$ are extracted directly from the exact orbit integral, Eq.~\eqref{eq:I_r0_SDL}, regularized at the turning point by the substitution $z=1-r_0/r=w^2$ (which removes the $1/\sqrt{r-r_0}$ singularity analytically while leaving the near-critical peak, of height $\propto1/\sqrt{r_0-r_{\rm ph}}$, fully resolved numerically), evaluated at $b/b_c-1=10^{-6},10^{-7},10^{-8}$ and fit to the logarithmic law Eq.~\eqref{eq:alpha_SDL_log}. Throughout, we quote the positive, literature-standard (Bozza) coefficient $\bar a>0$, so that $r_{\rm mag}>0$ in Eq.~\eqref{eq:rmag_SDL}, consistent with $|\bar a|=1$ already noted for the Schwarzschild limit below Eq.~\eqref{eq:bc_def_SDL}. This pipeline reproduces the closed-form Schwarzschild values $\bar a=1$, $\bar b=-0.40023$, $r_{\rm mag}=5\pi/\ln10=6.82188$ to the full quoted precision at $Q=K=0$, and the closed-form Reissner--Nordstr\"om photon sphere $r_{\rm ph}=\big(3M+\sqrt{9M^2-8Q^2}\big)/2$ to machine precision at $K=0$, $Q=0.3$; this $K=0$, $Q=0.3$ configuration -- Rastall-neutral and sector-independent, since the fluid term vanishes identically -- is quoted as the common \textbf{(RN)} reference row of Table~\ref{tab:obs_rastall}.

The results are summarized in Table~\ref{tab:obs_rastall}. In both sectors, increasing $K$ at fixed $\kappa\lambda$ enlarges the photon sphere and the critical impact parameter, so $\theta_\infty$ and $s$ increase while $r_{\rm mag}$ decreases monotonically. The dependence on $\kappa\lambda$ itself, however, is sector-dependent: because the fluid term in Eq.~\eqref{eq:f_final} is proportional to $K$ alone, with no residual $\kappa\lambda$-dependent normalization of the Schwarzschild or charge terms (Sec.~\ref{sec:field_eqs}), every column of Table~\ref{tab:obs_rastall} collapses onto the common \textbf{(RN)} value at $K=0$, independently of $\kappa\lambda$ -- $\kappa\lambda$ controls only the rate at which the observables grow with $K$, not an independent zero-$K$ offset. For dust, this growth rate is suppressed as $\kappa\lambda$ runs from $-0.02$ to $-0.10$ (e.g.\ at $K=0.4$, $\theta_\infty^{\rm Sgr A*}$ falls from $48.17$ to $38.38\,\mu$as); for radiation, by contrast, the growth rate is enhanced as $\kappa\lambda$ runs from $-0.10$ to $+0.10$ (at $K=0.4$, $\theta_\infty^{\rm Sgr A*}$ rises from $30.24$ to $43.10\,\mu$as) -- opposite trends that mirror the opposite signs of $\partial a_{\rm dust}/\partial(\kappa\lambda)$ and $\partial a_{\rm rad}/\partial(\kappa\lambda)$ noted in Sec.~\ref{sec:null_geodesics} (cf.\ the already-noted absence of a well-defined $b_c$ for $w_2=-1/2$).

\begin{table*}[tbh!]
\caption{Numerical estimation of strong-lensing observables for Sgr~A* and M87*, modelled as a charged ($Q=0.3$), Rastall-dressed, Cho--Kim anisotropic-fluid black hole, for the dust ($w_2=0$) and radiation ($w_2=1/3$) sectors. \textbf{(RN)} is the common, $\kappa\lambda$-independent $K=0$ reference (Reissner--Nordstr\"om at $Q=0.3$).}
\label{tab:obs_rastall}
\begin{tabular}{c c c c c c c c}
\multicolumn{1}{c}{} & \multicolumn{1}{c}{} & \multicolumn{1}{c}{} & \multicolumn{2}{c}{Sgr A*} & \multicolumn{2}{c}{M87*} & \multicolumn{1}{c}{} \\
$w_2$ & $\kappa\lambda$ & $K$ & $\theta_{\rm \infty}(\mu{\rm as})$ & $s(\mu{\rm as})$ & $\theta_{\rm \infty}(\mu{\rm as})$ & $s(\mu{\rm as})$ & $r_{\rm mag}$ \\
\hline
\textbf{(RN)} & 0 & 0.0 & 24.788 & 0.0333 & 19.541 & 0.0263 & 6.750 \\
\hline
0 (Dust) & -0.02 & 0.0 & 24.788 & 0.0333 & 19.541 & 0.0263 & 6.750 \\
 &  & 0.1 & 28.659 & 0.0577 & 22.593 & 0.0455 & 6.455 \\
 &  & 0.2 & 33.549 & 0.1023 & 26.448 & 0.0806 & 6.150 \\
 &  & 0.3 & 39.852 & 0.1865 & 31.416 & 0.1471 & 5.834 \\
 &  & 0.4 & 48.169 & 0.3511 & 37.973 & 0.2768 & 5.506 \\
&-0.06 & 0.0 & 24.788 & 0.0333 & 19.541 & 0.0263 & 6.750 \\
 &  & 0.1 & 28.029 & 0.0508 & 22.096 & 0.0401 & 6.525 \\
 &  & 0.2 & 31.864 & 0.0777 & 25.119 & 0.0612 & 6.301 \\
 &  & 0.3 & 36.426 & 0.1190 & 28.716 & 0.0938 & 6.077 \\
 &  & 0.4 & 41.888 & 0.1826 & 33.021 & 0.1439 & 5.856 \\
&-0.10 & 0.0 & 24.788 & 0.0333 & 19.541 & 0.0263 & 6.750 \\
 &  & 0.1 & 27.580 & 0.0464 & 21.742 & 0.0366 & 6.577 \\
 &  & 0.2 & 30.742 & 0.0643 & 24.234 & 0.0507 & 6.409 \\
 &  & 0.3 & 34.323 & 0.0885 & 27.057 & 0.0698 & 6.245 \\
 &  & 0.4 & 38.380 & 0.1210 & 30.256 & 0.0954 & 6.087 \\
\hline
1/3 (Radiation) & -0.10 & 0.0 & 24.788 & 0.0333 & 19.541 & 0.0263 & 6.750 \\
 &  & 0.1 & 26.144 & 0.0353 & 20.610 & 0.0278 & 6.748 \\
 &  & 0.2 & 27.505 & 0.0372 & 21.683 & 0.0294 & 6.746 \\
 &  & 0.3 & 28.871 & 0.0392 & 22.760 & 0.0309 & 6.744 \\
 &  & 0.4 & 30.242 & 0.0412 & 23.841 & 0.0325 & 6.742 \\
&0.00 & 0.0 & 24.788 & 0.0333 & 19.541 & 0.0263 & 6.750 \\
 &  & 0.1 & 26.660 & 0.0387 & 21.017 & 0.0305 & 6.687 \\
 &  & 0.2 & 28.614 & 0.0447 & 22.557 & 0.0352 & 6.629 \\
 &  & 0.3 & 30.649 & 0.0512 & 24.161 & 0.0404 & 6.574 \\
 &  & 0.4 & 32.765 & 0.0583 & 25.829 & 0.0459 & 6.523 \\
&0.10 & 0.0 & 24.788 & 0.0333 & 19.541 & 0.0263 & 6.750 \\
 &  & 0.1 & 28.166 & 0.0522 & 22.204 & 0.0412 & 6.510 \\
 &  & 0.2 & 32.219 & 0.0824 & 25.398 & 0.0649 & 6.268 \\
 &  & 0.3 & 37.120 & 0.1308 & 29.262 & 0.1031 & 6.025 \\
 &  & 0.4 & 43.099 & 0.2087 & 33.975 & 0.1645 & 5.783 \\
\end{tabular}
\end{table*}

\subsection{Constraints from EHT}

As in Sec.~\ref{sec:null_geodesics}, we take the angular radius $\theta_\infty$ as the shadow angular size, $\theta_{\rm sh}=2\theta_\infty$, and require the model prediction to fall within the $1\sigma$ EHT bounds for each source, at the fiducial charge $Q=0.3$ held fixed throughout: $\theta_{\rm sh}\in(41.7,55.6)\,\mu$as for Sgr~A* \cite{EventHorizonTelescope:2022xqj}, and $\theta_{\rm sh}\in(35.1,40.5)\,\mu$as for M87* \cite{banerjee2022shadows,EventHorizonTelescope:2019dse,Ali:2024ssf}. Since the common \textbf{(RN)} reference value noted above ($\theta_{\rm sh}=49.58\,\mu$as for Sgr~A*, $39.08\,\mu$as for M87*) already lies comfortably inside both $1\sigma$ windows, and $\theta_{\rm sh}$ increases monotonically with $K$ in every sector, the EHT bound on $K$ is one-sided ($0\le K\le K_{\max}$) for every $\kappa\lambda$ considered, and the lower edge of each window is never approached for $K\ge0$.

\begin{figure}[htbp]
\centering
\includegraphics[width=\columnwidth]{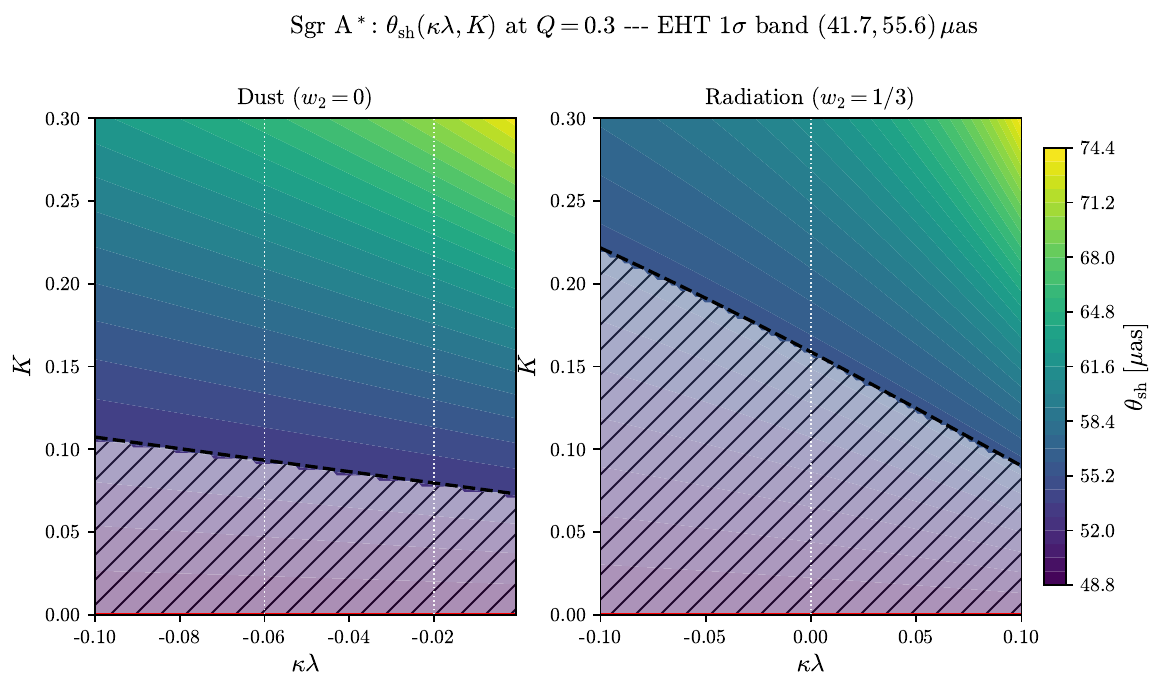}
\caption{Predicted shadow angular diameter $\theta_{\rm sh}(=2\theta_\infty)$ over the full $(\kappa\lambda,K)$ plane at fixed $Q=0.3$, for dust (left) and radiation (right), when Sgr~A* is modelled as the charged Rastall--Cho--Kim black hole. The dashed black line marks $\theta_{\rm sh}=55.6\,\mu$as; the hatched band satisfies the Sgr~A* $1\sigma$ bound $\theta_{\rm sh}\in(41.7,55.6)\,\mu$as. Vertical dotted lines mark the three representative $\kappa\lambda$ values discussed in the text; the lower edge of the $1\sigma$ window is never reached for $K\ge0$, so only the upper boundary is visible.}
\label{fig:consgr_rastall_2d}
\end{figure}

\paragraph*{Constraints from Sgr A*:} Figure~\ref{fig:consgr_rastall_2d} displays $\theta_{\rm sh}$ over the full $(\kappa\lambda,K)$ plane at fixed $Q=0.3$, for dust (left) and radiation (right), against the Sgr~A* $1\sigma$ window (hatched band; dashed black line, $\theta_{\rm sh}=55.6\,\mu$as). Vertical dotted lines mark three representative values of $\kappa\lambda$, along which the bounds below are read off. For dust, only the upper bound is ever reached within the plotted range, giving $K\lesssim0.080$ at $\kappa\lambda=-0.02$, widening mildly to $K\lesssim0.093$ at $\kappa\lambda=-0.06$ and $K\lesssim0.107$ at $\kappa\lambda=-0.10$. For radiation, the allowed window is comparatively wide and shrinks as $\kappa\lambda$ increases: $K\lesssim0.222$ at $\kappa\lambda=-0.10$, $K\lesssim0.159$ at $\kappa\lambda=0$, and $K\lesssim0.090$ at $\kappa\lambda=+0.10$.

\begin{figure}[htbp]
\centering
\includegraphics[width=\columnwidth]{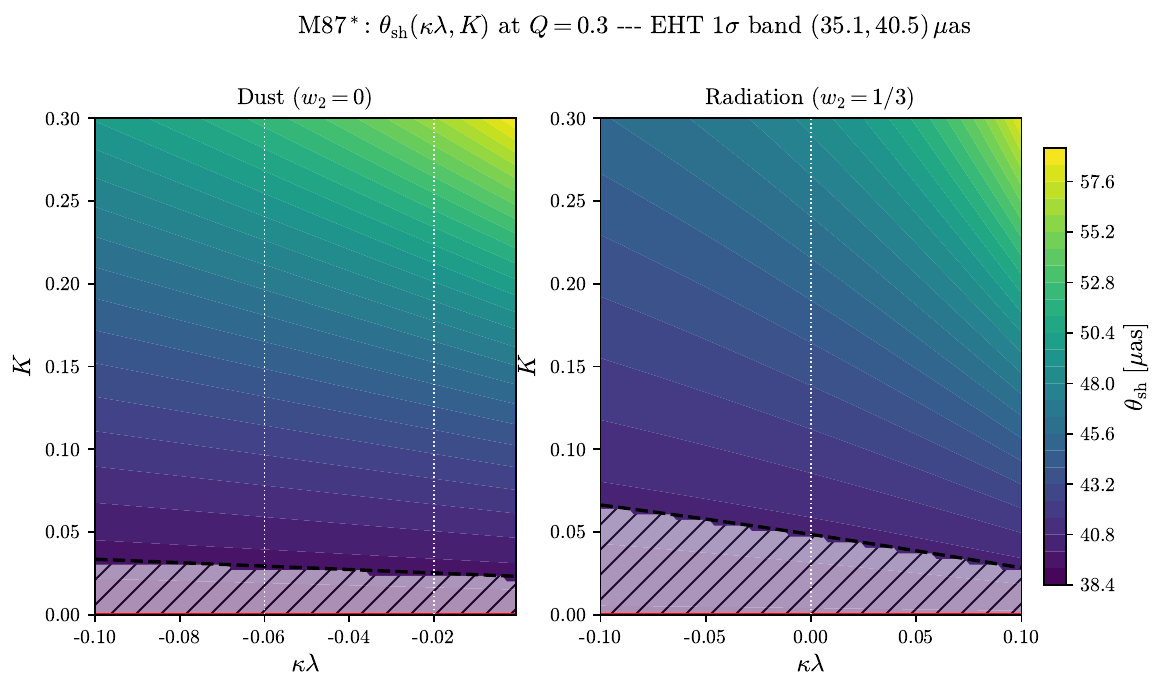}
\caption{As Fig.~\ref{fig:consgr_rastall_2d}, for M87*. The dashed black line marks $\theta_{\rm sh}=40.5\,\mu$as; the hatched band satisfies the M87* $1\sigma$ bound $\theta_{\rm sh}\in(35.1,40.5)\,\mu$as. Vertical dotted lines mark the three representative $\kappa\lambda$ values discussed in the text; as for Sgr~A*, only the upper boundary of the $1\sigma$ window is visible.}
\label{fig:conm87_rastall_2d}
\end{figure}

\paragraph*{Constraints from M87*:} Figure~\ref{fig:conm87_rastall_2d} shows the corresponding comparison against the tighter M87* window (hatched band; dashed black line, $\theta_{\rm sh}=40.5\,\mu$as), which in every case considered here supplies the more restrictive bound of the two sources. For dust, $K\lesssim0.025$ at $\kappa\lambda=-0.02$, $K\lesssim0.029$ at $\kappa\lambda=-0.06$, and $K\lesssim0.034$ at $\kappa\lambda=-0.10$. For radiation, $K\lesssim0.066$ at $\kappa\lambda=-0.10$, $K\lesssim0.049$ at $\kappa\lambda=0$, and $K\lesssim0.028$ at $\kappa\lambda=+0.10$. As for Sgr~A*, the lower M87* bound is never approached for $K\ge0$ at any $\kappa\lambda$ in the admissible window.

Taken together, the M87* bound is the binding constraint on the fluid amplitude $K$ throughout the admissible range of $\kappa\lambda$ in both sectors, restricting it to the few-percent level ($K\lesssim0.025$--$0.034$ for dust, $K\lesssim0.028$--$0.066$ for radiation) at the fiducial charge $Q=0.3$; the Sgr~A* window is systematically looser by a factor of about $3$ (ranging from $3.1$ to $3.4$ across the admissible grid), reflecting its comparatively broader $1\sigma$ interval. Within these bounds, the charged, Rastall-dressed, Cho--Kim anisotropic-fluid black hole remains fully consistent with both EHT shadow measurements.

\section{Conclusion}\label{sec:conclusion}

In this paper we have constructed an exact, static, spherically symmetric black hole solution of Rastall gravity, sourced simultaneously by an electric charge $Q$ and by the two-pressure, Cho--Kim-type anisotropic fluid ($p_1=-\rho$, $p_2=w_2\rho$). The purely electromagnetic sector remains traceless and Rastall-neutral at every stage, while the non-vanishing trace of the fluid alone sources the Ricci scalar; this evades, by construction, the no-go theorem of Toshmatov, Stuchl\'ik, and Ahmedov \cite{Toshmatov2023} against coupling a purely electrovacuum source to Rastall gravity, and our explicit solution separately confirms that their critical branch $\kappa\lambda=1/4$ forces the Cho--Kim fluid density to vanish once a charge is present. A second, genuinely resummable degenerate branch, located at the sector-dependent coupling $\kappa\lambda_c(w_2)=(2w_2-1)/[2(1+w_2)]$ where the mass-function exponent becomes marginal ($a=-1$), yields under a compensating double-scaling limit a logarithmic metric, $f(r)\to1+Q^2/r^2-2M_\star/r-(K_\star/r)\ln(r/r_1)$.

The central singularity is generically of Reissner--Nordstr\"om type, $\propto r^{-8}$, in every sector considered, full regularity being recovered only as $Q\to0$; the dark-energy-like sector is the richest of the three, developing a third, large-$r$ cosmological-type horizon that merges with and annihilates the outer black-hole horizon as $\kappa\lambda$ increases -- a Nariai-type merger beyond which no static exterior, and hence no photon sphere or shadow, survives. Using the Gauss--Bonnet theorem applied to the optical metric, we obtained the weak deflection angle as the sum of mass, charge, and fluid contributions, uncovering a residual, $b$-independent solid-angle-deficit term at the marginal dust value $a=0$ ($\hat\alpha_K|_{a=0}=\pi K/2\neq0$) that survives even though the fluid's contribution to the local Gaussian curvature vanishes there -- a result corroborated by the exactly solvable constant-$f(r)$ limit. In the strong-deflection limit, a genuine, distant-observer critical impact parameter $b_c$ exists only where $a(\lambda,w_2)<0$: unconditionally for radiation, only for $\kappa\lambda<0$ for dust, and never for the dark-energy-like sector.

Confronting the resulting observables $\theta_\infty$, $s$, and $r_{\rm mag}$ with Event Horizon Telescope shadow measurements of Sgr~A* and M87* \cite{EventHorizonTelescope:2022xqj,banerjee2022shadows,EventHorizonTelescope:2019dse,Ali:2024ssf} at fixed charge $Q=0.3$ places one-sided bounds on the fluid amplitude $K$, with the M87* data uniformly the tighter: $K\lesssim0.025$--$0.034$ for dust and $K\lesssim0.028$--$0.066$ for radiation, the Sgr~A* bound being looser by a factor of about three throughout. The charged, Rastall-dressed Cho--Kim black hole remains fully consistent with both measurements across the admissible $(\kappa\lambda,Q,K)$ parameter space.

This construction offers a second, physically and technically distinct route -- alongside the Lorentz-symmetry-breaking Kalb--Ramond route -- to environmentally dressed black holes, comfortably compatible with current shadow data; resolving the fine structure of the relativistic image sequence, rather than only the shadow diameter, would offer a handle for discriminating between them, bearing on the broader Visser/Darabi--Sakti debate over the physical distinguishability of Rastall gravity from General Relativity recalled in the Introduction. The complete horizon thermodynamics, thermodynamic geometry, and topological classification of this same solution are derived in a companion paper~\cite{PaperII_thermo}. Natural extensions include generalizing to rotating configurations for comparison with current and next-generation (ng)EHT interferometric data, and computing the quasinormal-mode spectrum of this charged, anisotropic-fluid spacetime as an independent gravitational-wave diagnostic accessible to future space-based detectors such as LISA.

\appendix

\section{\texorpdfstring{Derivation of the Approximate Root Eq.~\eqref{eq:photon_smallK} for Small $K$}{Derivation of the Approximate Root Equation for Small K}}\label{app:photonsphere}

We consider the photon-sphere equation \eqref{eq:photonsphere_general},
\begin{equation}\label{eq:appA1}
r^2-3Mr+2Q^2-\frac{K(2-a)}{2}\,r^{a+2}=0,
\end{equation}
with $a\equiv a(\lambda,w_2)$ held fixed and $K$ treated as a small parameter. Let
\[
G(r)\equiv r^2-3Mr+2Q^2,
\]
the charge-dressed, Rastall-neutral Reissner--Nordstr\"om piece recovered at $K=0$, so that \eqref{eq:appA1} reads
\begin{equation}\label{eq:appA2}
G(r)-\frac{2-a}{2}\,K\,r^{a+2}=0.
\end{equation}
We expand the root as
\begin{equation}\label{eq:appA3}
r(K)=r_{(0)}+r_{(1)}K+r_{(2)}K^2+\mathcal{O}(K^3).
\end{equation}

Substituting \eqref{eq:appA3} into \eqref{eq:appA2} and collecting powers of $K$ gives
\begin{equation}\label{eq:appA4}
G\bigl(r_{(0)}+r_{(1)}K+\cdots\bigr)-\frac{2-a}{2}\,K\bigl(r_{(0)}+r_{(1)}K+\cdots\bigr)^{a+2}=0.
\end{equation}

\paragraph*{Order $K^0$.} Setting $K=0$ in \eqref{eq:appA4} yields
\begin{equation}\label{eq:appA5}
G(r_{(0)})=0\ \Longleftrightarrow\ r_{(0)}^2-3Mr_{(0)}+2Q^2=0,
\end{equation}
a quadratic with roots $r_{(0)}=\bigl(3M\pm\sqrt{9M^2-8Q^2}\bigr)/2$. We retain the $+$ branch, the unique root reducing continuously to the Schwarzschild value $3M$ as $Q\to0$,
\begin{equation}\label{eq:appA6}
r_{(0)}=\frac{3M+\sqrt{9M^2-8Q^2}}{2},
\end{equation}
which is Eq.~\eqref{eq:r0_photon}.

\paragraph*{Order $K^1$.} Expanding $G(r_{(0)}+r_{(1)}K+\cdots)=G(r_{(0)})+G'(r_{(0)})\,r_{(1)}K+\mathcal{O}(K^2)$, with $G'(r)=2r-3M$, and noting that $\bigl(r_{(0)}+r_{(1)}K+\cdots\bigr)^{a+2}=r_{(0)}^{\,a+2}+\mathcal{O}(K)$ suffices at this order (the term already carries an overall factor of $K$), the $\mathcal{O}(K)$ part of \eqref{eq:appA4} is
\[
G'(r_{(0)})\,r_{(1)}-\frac{2-a}{2}\,r_{(0)}^{\,a+2}=0
\quad\Longrightarrow\quad
r_{(1)}=\frac{(2-a)\,r_{(0)}^{\,a+2}}{2\,G'(r_{(0)})}.
\]
From \eqref{eq:appA6}, $G'(r_{(0)})=2r_{(0)}-3M=\sqrt{9M^2-8Q^2}$, so
\begin{equation}\label{eq:appA7}
r_{(1)}=\frac{(2-a)\,r_{(0)}^{\,a+2}}{2\sqrt{9M^2-8Q^2}},
\end{equation}
which is Eq.~\eqref{eq:r1_photon}; together with \eqref{eq:appA6} this gives the small-$K$ expansion \eqref{eq:photon_smallK},
\begin{equation}\label{eq:appA8}
r_{\rm ph}(K)\approx r_{(0)}+\frac{(2-a)\,r_{(0)}^{\,a+2}}{2\sqrt{9M^2-8Q^2}}\,K+\mathcal{O}(K^2).
\end{equation}

\paragraph*{Consistency checks.} For $a=0$ (dust sector at $\lambda=0$), Eq.~\eqref{eq:appA1} is exactly quadratic, $(1-K)r^2-3Mr+2Q^2=0$, with closed-form root \eqref{eq:photon_dust_GR}; expanding this exact root to $\mathcal{O}(K)$ via the implicit-function theorem gives $r_{(1)}=r_{(0)}^2/\sqrt{9M^2-8Q^2}$, in agreement with \eqref{eq:appA7} at $a=0$. For $a=1$ (dark-energy-like sector at $\lambda=0$), Eq.~\eqref{eq:appA1} reduces to the cubic $(K/2)r^3-r^2+3Mr-2Q^2=0$ of Sec.~\ref{sec:null_geodesics}; the same implicit-function argument gives $r_{(1)}=r_{(0)}^3/(2\sqrt{9M^2-8Q^2})$, matching \eqref{eq:appA7} at $a=1$.

For the special value $a=2$ (equivalently $w_2=-1$, cf.\ Eq.~\eqref{eq:exponent_a}), the coefficient $2-a$ vanishes identically, so $r_{(1)}=0$ and the $K$-linear term in \eqref{eq:appA8} drops out. This is not merely a feature of the perturbative expansion: at $a=2$ the fluid term in the photon-sphere equation \eqref{eq:appA1} itself vanishes for every order in $K$, since its prefactor $(2-a)/2$ is zero; Eq.~\eqref{eq:appA1} collapses exactly to $r^2-3Mr+2Q^2=0$, giving
\[
r_{\rm ph}=\frac{3M+\sqrt{9M^2-8Q^2}}{2}=r_{(0)},
\]
independent of $K$ to all orders, in agreement with \eqref{eq:appA8}.

Finally, in the uncharged limit $Q\to0$, $r_{(0)}\to3M$ and $\sqrt{9M^2-8Q^2}\to3M$, so \eqref{eq:appA8} reduces to
\[
r_{\rm ph}(K)\approx3M+\frac{2-a}{2}\,(3M)^{a+1}\,K+\mathcal{O}(K^2),
\]
the uncharged, Rastall-dressed small-$K$ limit of the photon sphere for an arbitrary exponent $a(\lambda,w_2)$.

\section*{Declarations}

\subsection*{Ethics approval and consent to participate}
Not applicable.

\subsection*{Consent for publication}
Not applicable.

\subsection*{Availability of data and materials}
The data that support the findings of this study, including the scripts
used to generate the numerical solutions, and
lensing observables presented in this work, are available from the
corresponding author upon reasonable request. All analytical results are
derived in full within the manuscript. The Event Horizon Telescope mass,
distance, and shadow measurements of Sgr~A* and M87* used for comparison
in this work are publicly available in Refs.~\cite{Akiyama:2022,
EventHorizonTelescope:2022xqj, EventHorizonTelescope:2019dse,
Akiyama:2019mass, Do:2019txf, GRAVITY:2021xju}, with the underlying raw
2017 EHT observational data deposited at the CyVerse Data Commons
(DOI: 10.25739/kat4-na03).

\subsection*{Related manuscripts}
This manuscript is the first of two companion studies of the same
charged, Rastall-dressed, Cho--Kim anisotropic-fluid black hole. The
companion paper, deriving its horizon thermodynamics, thermodynamic
geometry, and topological classification, is submitted
separately~\cite{PaperII_thermo}. Both manuscripts are intended to be
read independently.

\subsection*{Competing interests}
The authors declare no conflict of interest.

\subsection*{Funding}
The authors declare that no funds, grants, or other support were received during the preparation of this manuscript.

\subsection*{Authors' contributions}
\textbf{A.~Lagheryeb}: Conceptualization, Methodology, Software,
Formal analysis, Investigation, Writing -- original draft,
Visualization. \textbf{A.~Daassou}: Conceptualization, Methodology, Software,
Validation, Writing -- review \& editing, Supervision, Project
administration. \textbf{T.~Toghrai}: Methodology, Software, Validation, Writing --
review \& editing. \textbf{R.~Benbrik}: Supervision, Writing -- review \& editing,
Funding acquisition.

\subsection*{Acknowledgements}
The authors acknowledge the support of the Laboratory of Physics,
Energy, Environment, and Applications (LP2EA), Faculty of Applied
Sciences of Safi, Cadi Ayyad University, for providing the research
facilities used in this work.

\bibliographystyle{unsrtnat}
\bibliography{1references1}

@article{Volker2022,
  author  = {Perlick, Volker and Tsupko, Oleg Yu.},
  title   = {Calculating black hole shadows: Review of analytical studies},
  journal = {Physics Reports},
  volume  = {947},
issue       ={2},
  pages   = {1--39},
  year    = {2022},
  doi     = {10.1016/j.physrep.2021.10.004},
  url     = {https://doi.org/10.1016/j.physrep.2021.10.004}
}

@article{ali2026parameter,
  title={Parameter estimation of Kerr-Bertotti-Robinson black holes using their shadows},
  author={Ali, Heena and Ghosh, Sushant G},
  journal={Journal of Cosmology and Astroparticle Physics},
  volume={2026},
  number={01},
  pages={018},
  year={2026},
  publisher={IOP Publishing}
}

@article{Ali:2024ssf,
    author = "Ali, Heena and Islam, Shafqat Ul and Ghosh, Sushant G.",
    title = "{Shadows and parameter estimation of rotating quantum corrected black holes and constraints from EHT observation of M87* and Sgr A*}",
    eprint = "2410.09198",
    archivePrefix = "arXiv",
    primaryClass = "gr-qc",
    doi = "10.1016/j.jheap.2025.100367",
    journal = "JHEAp",
    volume = "47",
    pages = "100367",
    year = "2025"
}

@article{kumar2026probing,
  title={Probing Lorentz symmetry violation through lensing observables of rotating black holes},
  author={Kumar, Arun and Islam, Shafqat Ul and Ghosh, Sushant G},
  journal={Physics of the Dark Universe},
  pages={102307},
  year={2026},
  publisher={Elsevier}
}

@article{Vachher:2024ezs,
    author = "Vachher, Amnish and Islam, Shafqat Ul and Kumar Walia, Rahul and Ghosh, Sushant G.",
    title = "{Testing strong gravitational lensing effects of supermassive black holes with string-inspired metric: Observational signatures and EHT constraints}",
    eprint = "2405.06501",
    archivePrefix = "arXiv",
    primaryClass = "gr-qc",
    doi = "10.1016/j.aop.2025.170084",
    journal = "Annals Phys.",
    volume = "480",
    pages = "170084",
    year = "2025"
}

@article{banerjee2022shadows,
  title={Do shadows of Sgr A* and M87* indicate black holes with a magnetic monopole charge?},
  author={Banerjee, Indrani and Sau, Subhadip and SenGupta, Soumitra},
  journal={arXiv preprint arXiv:2207.06034},
  year={2022}
}

@article{Kostelecky:2003fs,
    author = "Kostelecky, V. Alan",
    title = "{Gravity, Lorentz violation, and the standard model}",
    eprint = "hep-th/0312310",
    archivePrefix = "arXiv",
    reportNumber = "IUHET-461",
    doi = "10.1103/PhysRevD.69.105009",
    journal = "Phys. Rev. D",
    volume = "69",
    pages = "105009",
    year = "2004"
}

@article{Casana:2017jkc,
    author = "Casana, R. and Cavalcante, A. and Poulis, F. P. and Santos, E. B.",
    title = "{Exact Schwarzschild-like solution in a bumblebee gravity model}",
    eprint = "1711.02273",
    archivePrefix = "arXiv",
    primaryClass = "gr-qc",
    doi = "10.1103/PhysRevD.97.104001",
    journal = "Phys. Rev. D",
    volume = "97",
    number = "10",
    pages = "104001",
    year = "2018"
}

@ARTICLE{1985PThPh..73..288T,
       author = {{Tadaki}, S. and {Takagi}, S.},
        title = "{Phenomenological Theory of the Equilibrium State of the System with a Black Hole and Radiation}",
      journal = {Progress of Theoretical Physics},
         year = 1985,
        month = jan,
       volume = {73},
       number = {1},
        pages = {288-291},
          doi = {10.1143/PTP.73.288},
       adsurl = {https://ui.adsabs.harvard.edu/abs/1985PThPh..73..288T}
}

@article{kim2019spherically,
  title={Spherically symmetric wormholes with anisotropic matter},
  author={Kim, Hyeong-Chan and Lee, Youngone},
  journal={Journal of Cosmology and Astroparticle Physics},
  volume={2019},
  number={09},
  pages={001--001},
  year={2019}
}

@book{Stephani:2003tm,
    author = "Stephani, Hans and Kramer, D. and MacCallum, Malcolm A. H. and Hoenselaers, Cornelius and Herlt, Eduard",
    title = "{Exact solutions of Einstein's field equations}",
    doi = "10.1017/CBO9780511535185",
    isbn = "978-0-521-46702-5, 978-0-511-05917-9",
    publisher = "Cambridge Univ. Press",
    address = "Cambridge",
    series = "Cambridge Monographs on Mathematical Physics",
    year = "2003"
}

@article{Delgaty:1998uy,
    author = "Delgaty, M. S. R. and Lake, Kayll",
    title = "{Physical acceptability of isolated, static, spherically symmetric, perfect fluid solutions of Einstein's equations}",
    eprint = "gr-qc/9809013",
    archivePrefix = "arXiv",
    doi = "10.1016/S0010-4655(98)00130-1",
    journal = "Comput. Phys. Commun.",
    volume = "115",
    pages = "395--415",
    year = "1998"
}

@article{Herrera:1997plx,
    author = "Herrera, L. and Santos, N. O.",
    title = "{Local anisotropy in self-gravitating systems}",
    doi = "10.1016/S0370-1573(96)00042-7",
    journal = "Phys. Rept.",
    volume = "286",
    pages = "53--130",
    year = "1997"
}

@article{Carloni:2017bck,
    author = "Carloni, Sante and Vernieri, Daniele",
    title = "{Covariant Tolman-Oppenheimer-Volkoff equations. II. The anisotropic case}",
    eprint = "1709.03996",
    archivePrefix = "arXiv",
    primaryClass = "gr-qc",
    doi = "10.1103/PhysRevD.97.124057",
    journal = "Phys. Rev. D",
    volume = "97",
    number = "12",
    pages = "124057",
    year = "2018"
}

@article{sarkar2025study,
  title={Study on deflection angle, shadow, quasinormal modes, and greybody factor of the black hole surrounded by quintessence in Rastall gravity},
  author={Sarkar, Susmita and Sarkar, Nayan and Manna, Tuhina and Sarkar, Moumita and Rahaman, Farook},
  journal={arXiv preprint arXiv:2508.09221},
  year={2025}
}

@article{prihadi2020dynamics,
  title={Dynamics of charged and rotating NUT black holes in Rastall gravity},
  author={Prihadi, Hadyan L and Sakti, Muhammad FAR and Hikmawan, Getbogi and Zen, Freddy P},
  journal={International Journal of Modern Physics D},
  volume={29},
  number={03},
  pages={2050021},
  year={2020},
  publisher={World Scientific}
}

@article{Toshmatov2023,
  title={Can electromagnetic charge inhabit in Rastall gravity?},
  author={Toshmatov, Bobir and Stuchl{\'\i}k, Zden{\v{e}}k and Ahmedov, Bobomurat},
  journal={Physics of the Dark Universe},
  volume={41},
  pages={101257},
  year={2023},
  publisher={Elsevier}
}

@article{Darwin1959TheGF,
  title={The gravity field of a particle},
  author={Charles Galton Darwin},
  journal={Proceedings of the Royal Society of London. Series A. Mathematical and Physical Sciences},
  year={1959},
  volume={249},
  pages={180 - 194},
  url={https://api.semanticscholar.org/CorpusID:123952240}
}

@article{Virbhadra:1999nm,
    author = "Virbhadra, K. S. and Ellis, George F. R.",
    title = "{Schwarzschild black hole lensing}",
    eprint = "astro-ph/9904193",
    archivePrefix = "arXiv",
    doi = "10.1103/PhysRevD.62.084003",
    journal = "Phys. Rev. D",
    volume = "62",
    pages = "084003",
    year = "2000"
}

@article{Bozza:2001xd,
    author = "Bozza, V. and Capozziello, S. and Iovane, G. and Scarpetta, G.",
    title = "{Strong field limit of black hole gravitational lensing}",
    eprint = "gr-qc/0102068",
    archivePrefix = "arXiv",
    doi = "10.1023/A:1012292927358",
    journal = "Gen. Rel. Grav.",
    volume = "33",
    pages = "1535--1548",
    year = "2001"
}

@article{Bozza:2002zj,
    author = "Bozza, V.",
    title = "{Gravitational lensing in the strong field limit}",
    eprint = "gr-qc/0208075",
    archivePrefix = "arXiv",
    doi = "10.1103/PhysRevD.66.103001",
    journal = "Phys. Rev. D",
    volume = "66",
    pages = "103001",
    year = "2002"
}

@article{EventHorizonTelescope:2022xqj,
    author = "Akiyama, Kazunori and others",
    collaboration = "Event Horizon Telescope",
    title = "{First Sagittarius A* Event Horizon Telescope Results. VI. Testing the Black Hole Metric}",
    eprint = "2311.09484",
    archivePrefix = "arXiv",
    primaryClass = "astro-ph.HE",
    reportNumber = "FERMILAB-PUB-22-422-PPD",
    doi = "10.3847/2041-8213/ac6756",
    journal = "Astrophys. J. Lett.",
    volume = "930",
    number = "2",
    pages = "L17",
    year = "2022"
}

@article{EventHorizonTelescope:2021dqv,
    author = "Kocherlakota, Prashant and others",
    collaboration = "Event Horizon Telescope",
    title = "{Constraints on black-hole charges with the 2017 EHT observations of M87*}",
    eprint = "2105.09343",
    archivePrefix = "arXiv",
    primaryClass = "gr-qc",
    reportNumber = "FERMILAB-PUB-21-847-PPD",
    doi = "10.1103/PhysRevD.103.104047",
    journal = "Phys. Rev. D",
    volume = "103",
    number = "10",
    pages = "104047",
    year = "2021"
}

@article{Do:2019txf,
    author = "Do, Tuan and others",
    title = "{Relativistic redshift of the star S0-2 orbiting the Galactic center supermassive black hole}",
    eprint = "1907.10731",
    archivePrefix = "arXiv",
    primaryClass = "astro-ph.GA",
    doi = "10.1126/science.aav8137",
    journal = "Science",
    volume = "365",
    number = "6454",
    pages = "664--668",
    year = "2019"
}

@article{GRAVITY:2021xju,
    author = "Abuter, R. and others",
    collaboration = "GRAVITY",
    title = "{Mass distribution in the Galactic Center based on interferometric astrometry of multiple stellar orbits}",
    eprint = "2112.07478",
    archivePrefix = "arXiv",
    primaryClass = "astro-ph.GA",
    doi = "10.1051/0004-6361/202142465",
    journal = "Astron. Astrophys.",
    volume = "657",
    pages = "L12",
    year = "2022"
}

@article{Al-Badawi2026,
  title={Spherically symmetric black hole with king dark matter halo},
  author={Al-Badawi, Ahmad and Ahmed, Faizuddin},
  journal={The European Physical Journal C},
  volume={86},
  number={2},
  pages={139},
  year={2026},
  doi={10.1140/epjc/s10052-026-15361-4},
  url={https://doi.org/10.1140/epjc/s10052-026-15361-4},
  publisher={Springer}
}

@article{Al-Badawi2023,
  title={Particle dynamics and shadow of a regular non-minimal magnetic black hole},
  author={Al-Badawi, Ahmad and Owaidat, M. Q.},
  journal={General Relativity and Gravitation},
  volume={55},
  number={11},
  pages={131},
  year={2023},
  doi={10.1007/s10714-023-03180-x},
  url={https://doi.org/10.1007/s10714-023-03180-x},
  publisher={Springer}
}

@article{ALBADAWI2025185,
title = {A new black hole coupled with nonlinear electrodynamics surrounded by quintessence: Thermodynamics, geodesics, and Regge–Wheeler potential},
journal = {Chinese Journal of Physics},
volume = {94},
pages = {185-203},
year = {2025},
issn = {0577-9073},
doi = {https://doi.org/10.1016/j.cjph.2025.01.021},
url = {https://www.sciencedirect.com/science/article/pii/S057790732500022X},
author = {Ahmad Al-Badawi and Faizuddin Ahmed},
}

@article{Bozza:2008ev,
    author = "Bozza, V.",
    title = "{A Comparison of approximate gravitational lens equations and a proposal for an improved new one}",
    eprint = "0807.3872",
    archivePrefix = "arXiv",
    primaryClass = "gr-qc",
    doi = "10.1103/PhysRevD.78.103005",
    journal = "Phys. Rev. D",
    volume = "78",
    pages = "103005",
    year = "2008"
}

@article{islam2020gravitational,
  title={Gravitational lensing by black holes in the 4 D Einstein-Gauss-Bonnet gravity},
  author={Islam, Shafqat Ul and Kumar, Rahul and Ghosh, Sushant G},
  journal={Journal of Cosmology and Astroparticle Physics},
  volume={2020},
  number={09},
  pages={030--030},
  year={2020}
}

@article{Kumar:2020sag,
    author = "Kumar, Rahul and Islam, Shafqat Ul and Ghosh, Sushant G.",
    title = "{Gravitational lensing by charged black hole in regularized $4D$ Einstein{\textendash}Gauss{\textendash}Bonnet gravity}",
    eprint = "2004.12970",
    archivePrefix = "arXiv",
    primaryClass = "gr-qc",
    doi = "10.1140/epjc/s10052-020-08606-3",
    journal = "Eur. Phys. J. C",
    volume = "80",
    number = "12",
    pages = "1128",
    year = "2020"
}

@article{Islam:2022ybr,
    author = "Islam, Shafqat Ul and Ghosh, Sushant G. and Maharaj, Sunil D.",
    title = "{Strong gravitational lensing by Bardeen black holes in 4D EGB gravity: Constraints from supermassive black holes}",
    eprint = "2203.00957",
    archivePrefix = "arXiv",
    primaryClass = "gr-qc",
    doi = "10.1016/j.cjph.2024.03.044",
    journal = "Chin. J. Phys.",
    volume = "89",
    pages = "1710--1724",
    year = "2024"
}

@article{Cho:2017nhx,
    author = "Cho, Inyong and Kim, Hyeong-Chan",
    title = "{Simple black holes with anisotropic fluid}",
    eprint = "1703.01103",
    archivePrefix = "arXiv",
    primaryClass = "gr-qc",
    doi = "10.1088/1674-1137/43/2/025101",
    journal = "Chin. Phys. C",
    volume = "43",
    number = "2",
    pages = "025101",
    year = "2019"
}

@article{Akiyama:2019mass,
	Archiveprefix = {arXiv},
	Author = {{[The Event Horizon Telescope Collaboration]} and Akiyama, Kazunori and others},
	Collaboration = {Event Horizon Telescope},
	Doi = {10.3847/2041-8213/ab1141},
	Eprint = {1906.11243},
	Journal = {Astrophys. J. Lett.},
	Number = {1},
	Pages = {L6},
	Primaryclass = {astro-ph.GA},
	Title = {{First M87 Event Horizon Telescope Results. VI. The Shadow and Mass of the Central Black Hole}},
	Volume = {875},
	Year = {2019}}

@article{Kumar:2020,
	Author = {Rahul Kumar and Sushant G. Ghosh},
	Doi = {10.1088/1475-7516/2020/07/053},
	Journal = {Journal of Cosmology and Astroparticle Physics},
	Month = {jul},
	Number = {07},
	Pages = {053--053},
	Publisher = {{IOP} Publishing},
	Title = {Rotating black holes in 4$D$ Einstein-Gauss-Bonnet gravity and its shadow},
	Url = {https://doi.org/10.1088/1475-7516/2020/07/053},
	Volume = {2020},
	Year = 2020}

@article{Akiyama:2022,
	Author = {{[The Event Horizon Telescope Collaboration]} and Akiyama, Kazunori and others},
	Collaboration = {Event Horizon Telescope},
	Doi = {10.3847/2041-8213/ac6674},
	Journal = {Astrophys. J. Lett.},
	Number = {2},
	Pages = {L12},
	Primaryclass = {astro-ph.GA},
	Title = {{First Sagittarius A{$^{*}$} Event Horizon Telescope results. I. The shadow of the supermassive black hole in the center of the Milky Way.}},
	Volume = {930},
	Year = {2022}}

@article{EventHorizonTelescope:2019dse,
	Archiveprefix = {arXiv},
	Author = {Akiyama, Kazunori and others},
	Collaboration = {Event Horizon Telescope},
	Doi = {10.3847/2041-8213/ab0ec7},
	Eprint = {1906.11238},
	Journal = {Astrophys. J. Lett.},
	Pages = {L1},
	Primaryclass = {astro-ph.GA},
	Title = {{First M87 Event Horizon Telescope Results. I. The Shadow of the Supermassive Black Hole}},
	Volume = {875},
	Year = {2019}}

@article{Afrin:2021wlj,
    author = "Afrin, Misba and Ghosh, Sushant G.",
    title = "{Testing Horndeski Gravity from EHT Observational Results for Rotating Black Holes}",
    eprint = "2110.05258",
    archivePrefix = "arXiv",
    primaryClass = "gr-qc",
    doi = "10.3847/1538-4357/ac6dda",
    journal = "Astrophys. J.",
    volume = "932",
    number = "1",
    pages = "51",
    year = "2022"
}

@article{Nojiri:2010wj,
    author = "Nojiri, Shin'ichi and Odintsov, Sergei D.",
    title = "{Unified cosmic history in modified gravity: from F(R) theory to Lorentz non-invariant models}",
    eprint = "1011.0544",
    archivePrefix = "arXiv",
    primaryClass = "gr-qc",
    doi = "10.1016/j.physrep.2011.04.001",
    journal = "Phys. Rept.",
    volume = "505",
    pages = "59--144",
    year = "2011"
}

@book{Hawking:1973uf,
    author = "Hawking, Stephen W. and Ellis, George F. R.",
    title = "{The Large Scale Structure of Space-Time}",
    doi = "10.1017/9781009253161",
    isbn = "978-1-009-25316-1, 978-1-009-25315-4, 978-0-521-20016-5, 978-0-521-09906-6, 978-0-511-82630-6, 978-0-521-09906-6",
    publisher = "Cambridge University Press",
    series = "Cambridge Monographs on Mathematical Physics",
    month = "2",
    year = "2023"
}

@book{Wald:1984rg,
    author = "Wald, Robert M.",
    title = "{General Relativity}",
    doi = "10.7208/chicago/9780226870373.001.0001",
    publisher = "Chicago Univ. Pr.",
    address = "Chicago, USA",
    year = "1984"
}

@article{einstein1915feldgleichungen,
       author = {{Einstein}, Albert},
        title = "{Die Feldgleichungen der Gravitation}",
      journal = {Sitzungsberichte der K{\"o}niglich Preussischen Akademie der Wissenschaften},
         year = 1915,
        month = jan,
        pages = {844-847},
       adsurl = {https://ui.adsabs.harvard.edu/abs/1915SPAW.......844E}
}

@article{Capozziello:2011et,
    author = "Capozziello, Salvatore and De Laurentis, Mariafelicia",
    title = "{Extended Theories of Gravity}",
    eprint = "1108.6266",
    archivePrefix = "arXiv",
    primaryClass = "gr-qc",
    doi = "10.1016/j.physrep.2011.09.003",
    journal = "Phys. Rept.",
    volume = "509",
    pages = "167--321",
    year = "2011"
}

@article{Ishihara2016,
  title = {Gravitational bending angle of light for finite distance and the Gauss-Bonnet theorem},
  author = {Ishihara, Asahi and Suzuki, Yusuke and Ono, Toshiaki and Kitamura, Takao and Asada, Hideki},
  journal = {Phys. Rev. D},
  volume = {94},
  issue = {8},
  pages = {084015},
  numpages = {9},
  year = {2016},
  month = {Oct},
  publisher = {American Physical Society},
  doi = {10.1103/PhysRevD.94.084015},
  url = {https://link.aps.org/doi/10.1103/PhysRevD.94.084015}
}

@article{Ishihara2017,
  title = {Finite-distance corrections to the gravitational bending angle of light in the strong deflection limit},
  author = {Ishihara, Asahi and Suzuki, Yusuke and Ono, Toshiaki and Asada, Hideki},
  journal = {Phys. Rev. D},
  volume = {95},
  issue = {4},
  pages = {044017},
  numpages = {7},
  year = {2017},
  month = {Feb},
  publisher = {American Physical Society},
  doi = {10.1103/PhysRevD.95.044017},
  url = {https://link.aps.org/doi/10.1103/PhysRevD.95.044017}
}

@article{gibbons_applications_2008,
	title = {Applications of the {Gauss}–{Bonnet} theorem to gravitational lensing},
	volume = {25},
	issn = {0264-9381, 1361-6382},
	url = {https://iopscience.iop.org/article/10.1088/0264-9381/25/23/235009},
	doi = {10.1088/0264-9381/25/23/235009},
	number = {23},
	urldate = {2026-02-12},
	journal = {Classical and Quantum Gravity},
	author = {Gibbons, G W and Werner, M C},
	month = dec,
	year = {2008},
	pages = {235009},
}

@article{werner_gravitational_2012,
	title = {Gravitational lensing in the {Kerr}-{Randers} optical geometry},
	volume = {44},
	copyright = {http://www.springer.com/tdm},
	issn = {0001-7701, 1572-9532},
	url = {http://link.springer.com/10.1007/s10714-012-1458-9},
	doi = {10.1007/s10714-012-1458-9},
	language = {en},
	number = {12},
	urldate = {2026-02-12},
	journal = {General Relativity and Gravitation},
	author = {Werner, M. C.},
	month = dec,
	year = {2012},
	pages = {3047--3057},
}

@article{Rastall:1972,
  author  = {Rastall, P.},
  title   = {Generalization of the Einstein Theory},
  journal = {Phys. Rev. D},
  volume  = {6},
  pages   = {3357--3359},
  year    = {1972},
  doi     = {10.1103/PhysRevD.6.3357}
}

@article{Visser:2018,
  author  = {Visser, Matt},
  title   = {Rastall gravity is equivalent to Einstein gravity},
  journal = {Phys. Lett. B},
  volume  = {782},
  pages   = {83--86},
  year    = {2018},
  doi     = {10.1016/j.physletb.2018.05.028},
  eprint  = {1711.11500}
}

@article{Darabi:2018xst,
  author  = {Darabi, F. and Moradpour, H. and Licata, I. and Heydarzade, Y. and Corda, C.},
  title   = {Einstein and Rastall Theories of Gravitation in Comparison},
  journal = {Eur. Phys. J. C},
  volume  = {78},
  pages   = {25},
  year    = {2018},
  doi     = {10.1140/epjc/s10052-017-5502-5},
  eprint  = {1712.09307}
}

@article{sakti2020kerr,
  title={Kerr--Newman--NUT--Kiselev black holes in Rastall theory of gravity and Kerr/CFT correspondence},
  author={Sakti, Muhammad FAR and Suroso, Agus and Zen, Freddy P},
  journal={Annals of Physics},
  volume={413},
  pages={168062},
  year={2020},
  publisher={Elsevier}
}

@article{Heydarzade:2017hgp,
  author  = {Heydarzade, Y. and Darabi, F.},
  title   = {Black hole solutions surrounded by perfect fluid in Rastall theory},
  journal = {Phys. Lett. B},
  volume  = {771},
  pages   = {365--373},
  year    = {2017},
  doi     = {10.1016/j.physletb.2017.05.064},
  eprint  = {1702.07766}
}

@article{kumar2021shadows,
  title={Shadows of black hole surrounded by anisotropic fluid in Rastall theory},
  author={Kumar, Rahul and Singh, Balendra Pratap and Ali, Md Sabir and Ghosh, Sushant G},
  journal={Physics of the Dark Universe},
  volume={34},
  pages={100881},
  year={2021},
  eprint={1712.09793},
  archivePrefix={arXiv},
  primaryClass={gr-qc},
  publisher={Elsevier}
}

@article{sadeghi2023phase,
  title={The phase transition of Rastall AdS black hole with cloud of strings and quintessence},
  author={Sadeghi, Mehdi and Rahmani, Faramarz},
  journal={International Journal of Modern Physics A},
  volume={38},
  number={20},
  pages={2350102},
  year={2023},
  publisher={World Scientific}
}

@article{guo2021shadow,
  title={The shadow and photon sphere of the charged black hole in Rastall gravity},
  author={Guo, Sen and He, Ke-Jian and Li, Guan-Ru and Li, Guo-Ping},
  journal={Classical and Quantum Gravity},
  volume={38},
  number={16},
  pages={165013},
  year={2021},
  publisher={IOP Publishing}
}

@inproceedings{badia2023shadow,
  title={Shadow of a charged black hole surrounded by an anisotropic matter field},
  author={Bad{\'\i}a, Javier and Eiroa, Ernesto F},
  booktitle={The Sixteenth Marcel Grossmann Meeting on Recent Developments in Theoretical and Experimental General Relativity, Astrophysics and Relativistic Field Theories: Proceedings of the MG16 Meeting on General Relativity; 5--10 July 2021},
  pages={1343--1350},
  year={2023},
  organization={World Scientific}
}

@misc{Sekhmani:2026kr,
    author = "Sekhmani, Y. and Al-Badawi, A. and Fathi, Mohsen and Vachher, A. and Ghosh, Sushant G.",
    title = "{Black hole solutions surrounded by an anisotropic fluid in a Kalb--Ramond two--form background}",
    eprint = "2603.07052",
    archivePrefix = "arXiv",
    primaryClass = "gr-qc",
    month = "3",
    year = "2026"
}

@unpublished{PaperII_thermo,
  author = {Lagheryeb, A. and Daassou, A. and Toghrai, T. and Benbrik, R.},
  title  = {Horizon Thermodynamics, Weinhold--Ruppeiner Geometries, and Topological Classification of Charged Black Holes in Rastall Gravity with an Anisotropic Cho--Kim Fluid},
  note   = {Companion paper, submitted to Eur.\ Phys.\ J.\ C},
  year   = {2026}
}

\end{document}